\documentclass[aps,prd,twocolumn,longbibliography,nofootinbib,floatfix,preprintnumbers]{revtex4-2}

\usepackage{amsmath,amssymb,bm}
\usepackage{graphicx}
\usepackage{xcolor}
\usepackage[colorlinks=true,linkcolor=blue,citecolor=blue,urlcolor=blue]{hyperref}

\newif\ifshowchanges
\showchangesfalse
\ifshowchanges
  \DeclareRobustCommand{\chg}[1]{{\color{red}\hypersetup{citecolor=red,linkcolor=red}#1}}
  \DeclareRobustCommand{\why}[1]{\textsuperscript{\color{red}\textsf{[#1]}}}
  \newcommand{\citeadd}[2]{\cite{#1}\chg{\cite{#2}}}
\else
  \DeclareRobustCommand{\chg}[1]{#1}
  \DeclareRobustCommand{\why}[1]{}
  \newcommand{\citeadd}[2]{\cite{#1,#2}}
\fi
\newcommand{\chgsec}[1]{\texorpdfstring{\chg{#1}}{#1}}

\newcommand{\eps}{\varepsilon}
\newcommand{\GALI}{\mathrm{GALI}_2}
\newcommand{\Binf}{B_\infty}
\newcommand{\avg}[1]{\langle #1\rangle}
\newcommand{\lt}{\widehat\lambda_t}
\newcommand{\ltau}{\widehat\lambda_\tau^{\rm dir}}

\begin{document}

\title{Chaotic motion of charged particles around horizonless compact objects in Einstein-scalar-Maxwell
theories}
\preprint{YITP-26-186}

\author{Surojit Dalui}
\email{surojitdalui003@gmail.com}
%\affiliation{Department of Physics, Shanghai University, 99 Shangda Road, Shanghai 200444, China}
\affiliation{Center for Gravitational Physics and Quantum Information, Yukawa Institute for Theoretical Physics, Kyoto University, 606-8502, Kyoto, Japan}

\author{Antonio De Felice}
\email{antonio.defelice@yukawa.kyoto-u.ac.jp}
\affiliation{Center for Gravitational Physics and Quantum Information, Yukawa Institute for Theoretical
Physics, Kyoto University, 606-8502, Kyoto, Japan}

\date{\today}

\begin{abstract}
Charged particles moving in magnetic fields around black holes often move chaotically, and particles held 
% ADF
%close to a horizon are known to be unstable. Can such chaos arise without a horizon, and without a light ring?
 close to a horizon can be unstable. Can such chaos arise without a horizon, and without a light ring?
We study massive charged particles around the regular, horizonless compact objects of an analytic family of Einstein--scalar--Maxwell theories, in a weak magnetic field that is uniform far from the object. We construct this field and find that it is weaker inside the object than far away. For six backgrounds without light rings, from a shallow gravitational well to one just above the light-ring threshold, we follow the same particle over long times with Poincar\'e sections, the generalized alignment index $\mathrm{GALI}_2$, and finite-time Lyapunov exponents in coordinate and proper time. Around the moderately compact objects every orbit we follow is chaotic; just above the light-ring threshold regular and chaotic orbits coexist, with the same classification in two independent codes; around the shallow well all orbits appear regular. Chaos appears only where the particle can reach deep into the well, although the depth does not decide the fate of every orbit, and it does not follow the curvature, which inside the most compact object far exceeds its value at a black-hole horizon. Charged-particle chaos therefore needs neither a horizon nor a light ring.
\end{abstract}

\maketitle

%%%%%%%%%%%%%%%%%%%%%%%%%%%%%%%%%%%%%%%%%%%%%%%%%%%%%%%%%%%%%%%%%%%%%%%%%%%%%%%%%%%%%%%%%%%%%%%%%%%%%%%%%%%%%
\section{Introduction}\label{sec:intro}

Gravitational waves and images of the regions surrounding compact objects provide tests of strong
gravity~\citeadd{Abbott:2016blz,EHT:2019dse}{Abbott:2017oio,EHT:2022wkp,Will:2014kxa,Berti:2015itd,Barack:2018yly}.
These observations motivate the study of regular, horizonless alternatives to black holes and of the dynamics they
support~\cite{Cardoso:2019rvt,Cardoso:2016rao}\chg{, such as boson and Proca stars and
% ADF
%gravastars~\cite{Kaup:1968zz,Ruffini:1969qy,Schunck:2003kk,Liebling:2012fv,Brito:2015pxa,Mazur:2001fv} and regular
gravastars~\cite{Kaup:1968zz,Ruffini:1969qy,Schunck:2003kk,Liebling:2012fv,Brito:2015pxa,Mazur:2001fv}. Related studies consider regular black holes~\cite{Bardeen:1968,AyonBeato:1998ub,Bronnikov:2000vy,Dymnikova:2004zc,Hayward:2005gi,DeFelice:2024seu}}.\why{C13}
Among such alternatives, Einstein--scalar--Maxwell (ESM) theories admit compact configurations supported by a real
scalar field coupled to a dark electromagnetic field\chg{~\cite{Gaillard:1981rj,Gibbons:1987ps,Garfinkle:1990qj,Herdeiro:2018wub,Holdom:1985ag,Fabbrichesi:2020wbt}}.
A scalar-dependent gauge coupling can produce an asymptotically flat geometry with a regular centre, even when that
coupling itself diverges at the origin~\citeadd{Herdeiro:2019iwl,DeFelice:2024ops,DeFelice:2025eco}{Herdeiro:2019mbz}.
An analytic ESM family is particularly useful for separating the effects of the background geometry from those of
an external perturbation: its central redshift is controlled by one parameter, and the domain without null
circular orbits, or light rings, is known~\cite{DeFelice:2026lr}.

The orbital question is distinct from the stability of the object supporting the geometry. Stable light rings can
lead to long-lived trapping and motivate additional stability concerns~\citeadd{Keir:2014oka,Cunha:2017qtt}{Cunha:2020azh}.
We therefore study backgrounds without light rings. Their absence does not establish global or nonlinear stability,
but it allows a direct question: can charged-particle motion exhibit chaos without either a horizon or a light
ring?

Geodesic motion in a static, spherically symmetric spacetime is integrable because spherical symmetry provides the
necessary conserved angular momenta. An external magnetic field preserves axial symmetry while breaking the full
spherical symmetry. Its Lorentz force can appreciably affect a charged particle even when its stress is too small
to change the metric. Such fields are a standard setting for studying nonintegrable motion around black
holes~\cite{Wald:1974np,Frolov:2010mi,Kopacek:2010yr,Kopacek:2014moa,Panis:2019sne}. Regular and chaotic
trajectories can then coexist in the same phase space~\citeadd{Lichtenberg:1992,Contopoulos:2002}{Poincare:1892,Kolmogorov:1954,Moser:1962,Arnold:1963,Henon:1964,Ott:2002}.
Determining which behavior occurs requires specifying both the background and the initial state, rather than
inferring orbital instability from a geometric parameter alone.

\chg{Chaos in general relativity has been studied in static axisymmetric
spacetimes~\cite{Sota:1995ms,Vieira:1996zf,Letelier:1996he}, around black holes surrounded by discs or
rings~\cite{Semerak:2010lzj,Witzany:2015yqa}, for spinning test
bodies~\cite{Suzuki:1996gm,Hartl:2002ig,Zelenka:2019nyp,Dalui:2026spin}, in compact
binaries~\cite{Levin:1999zx,Cornish:2003ig} and in dark-matter environments~\cite{Das:2025emri}. It has observable
consequences: for extreme-mass-ratio inspirals, which a space-based detector such as LISA will
observe~\cite{LISA:2017pwj,Babak:2017tow}, the loss of integrability leaves plateaus in the ratio of the orbital
frequencies and glitches in the waveform~\cite{Gair:2007kr,Apostolatos:2009vu,LukesGerakopoulos:2010rc,Destounis:2020kss,Destounis:2021mqv}.
Around magnetized black holes, building on Wald's solution and its generalizations~\cite{Ernst:1976,Bicak:1980du,Aliev:1989sw},
the orbits, escape and acceleration of charged
particles~\cite{AlZahrani:2013sz,Kolos:2015iva,Tursunov:2016dss,Shiose:2014bqa,Frolov:2011ea,Stuchlik:2015nlt,Tursunov:2020juz}
and the transition from regular to chaotic motion~\cite{Takahashi:2008zh} have been studied in detail. Much less
is known for horizonless objects; charged particles around a weakly magnetized naked singularity~\cite{Babar:2015kaa}
and the chaotic lensing of light by boson stars~\cite{Cunha:2016bjh} are two examples.}\why{C2}

% ADF
% A further motivation comes from the dynamics close to horizons. Particles held near a black-hole horizon by
%external forces separate exponentially, at a rate set by the surface gravity
A further motivation comes from the dynamics close to horizons. Particles near unstable equilibria maintained close to a black-hole horizon by external forces can separate exponentially, at a rate set by the surface gravity
$\kappa$~\cite{Hashimoto:2016dfz,Dalui:2018qqv,Dalui:2019esx,Dalui:2020qpt}, and a horizon can make otherwise
integrable motion chaotic~\cite{Dalui:2018qqv,Dalui:2019umw,Dalui:2021tvy,Bera:2021lgw,Das:2023ess,Das:2024iuf,Dalui:2025sds}.
This rate is the classical counterpart of the bound $\lambda\le2\pi T/\hbar=\kappa$ on the growth of
out-of-time-order correlators~\cite{Larkin:1969,Sekino:2008he,Shenker:2013pqa,Maldacena:2015waa}. These results
concern particles kept near a horizon: they do not imply that every orbit around a black hole is chaotic, a
classical orbital exponent is not automatically the quantum rate bounded in Ref.~\cite{Maldacena:2015waa}, charged
particles can exceed that rate in specific situations~\cite{Zhao:2018wkl,Kan:2021blg,Lei:2020clg,Lei:2024qpu}, and
chaos persists even for extremal black holes, which have $\kappa=0$~\cite{Dalui:2026ext}. A regular, horizonless
object with a deep gravitational well asks the complementary question: is strong gravity, without a horizon and
without a light ring, enough to make charged-particle motion chaotic?

We address this problem in three steps. First, we construct the regular ordinary magnetic test field on the ESM
geometry. The field is distinct from the dark gauge field supporting the compact object, and the particle carries
only ordinary electric charge. Second, we derive the reduced Hamiltonian and its allowed configuration regions,
which define a common initial-state prescription. Third, we integrate the orbits and their tangent flows,
combining Poincar\'e sections, the generalized alignment index, and finite-time stretching rates. Coordinate time
and particle proper time are treated with their respective variational equations. Numerical refinement and
successive late-time windows then test the stability of the ensemble observables.

The principal comparison uses six light-ring-free backgrounds spanning a near-threshold deep well, four
intermediate wells, and a shallow-well control. Its purpose is to establish which orbital behaviors occur at fixed
mass-normalized particle parameters and how robust their finite-time diagnostics are. Shorter parameter scans then
examine the dependence on magnetic coupling, angular momentum, and overall mass scale. The study concerns a
conservative test-particle system; radiation reaction and plasma dynamics would be needed to connect these
trajectories to an emission model.

\chg{Our main results are the following.}\why{C2}
\begin{itemize}\setlength{\itemsep}{1pt}\setlength{\parskip}{0pt}\setlength{\topsep}{2pt}
\item \chg{The uniform-field (Wald) potential does not solve the Maxwell equation on these backgrounds. The regular
field is weaker inside the object: at the centre by $3.5\%$ for $N_0=0.9$ and by $70\%$ for $N_0=0.043$.}
\item \chg{The curvature is finite everywhere but strong: for $N_0=0.043$ its maximum is about 24 times the value
at the horizon of a Schwarzschild black hole of the same mass. It is dominated by the matter (Ricci) part.}
\item \chg{Charged-particle chaos occurs without a horizon or a light ring. All selected orbits are chaotic for
$0.2\le N_0\le0.5$; regular and chaotic orbits coexist at $N_0=0.043$; all appear regular at $N_0=0.9$. Two
independent codes give the same classification, orbit by orbit.}
\item \chg{Across all our runs, chaos appears only when the particle can reach deep enough into the gravitational
well, but the depth does not classify individual orbits, and the chaos does not follow the curvature.}
\item \chg{In a test with $N_0=0.5$, Schwarzschild and extremal Reissner--Nordstr\"om black holes of the same mass
give more chaotic orbits and larger rates for the same particle; the numbers depend on how the particles are
matched.}
\end{itemize}

Section~\ref{sec:geometry} introduces the geometry\chg{, its curvature} and its light-ring-free domain.
Sections~\ref{sec:field} and \ref{sec:dynamics} construct the magnetic field and particle dynamics.
Section~\ref{sec:method} defines the initial states, chaos diagnostics, and numerical consistency tests. The results
and parameter dependence are presented in Secs.~\ref{sec:results} and \ref{sec:scans}, \chg{Sec.~\ref{sec:bh}
compares them with black holes,} followed by the conclusions in Sec.~\ref{sec:conclusions}. Appendix~\ref{app:field}
gives the numerical construction of the magnetic profile\chg{, Appendix~\ref{app:numerics} the numerical
configurations and consistency tests, and Appendix~\ref{app:curvature} the closed-form curvature}. We use $G=c=1$,
metric signature $(-,+,+,+)$, and the ADM mass $M$ as the common length and time scale.

%%%%%%%%%%%%%%%%%%%%%%%%%%%%%%%%%%%%%%%%%%%%%%%%%%%%%%%%%%%%%%%%%%%%%%%%%%%%%%%%%%%%%%%%%%%%%%%%%%%%%%%%%%%%%
\section{Geometry and the light-ring-free domain}\label{sec:geometry}

\subsection{The ESM background and the mass scale}\label{sec:background}

We first specify the geometry in which the particle moves. The Einstein--scalar--Maxwell theories considered here
have action
\begin{equation}\label{eq:action}
% ADF
%S_{\rm ESM}=\int d^4x\sqrt{-g}\left[\frac{M_{\rm Pl}^2}{2}R+X+\mu(\phi)F_d\right],
%\end{equation}
%where $M_{\rm Pl}$ is the reduced Planck mass, $R$ is the Ricci scalar, $X=-\partial_\mu\phi\,\partial^\mu\phi/2$,
S_{\rm ESM}=\int d^4x\sqrt{-g}\left[\frac{M_{\rm Pl}^2}{2}\,\mathcal R+X+\mu(\phi)F_d\right],
\end{equation}
 where $M_{\rm Pl}$ is the reduced Planck mass, $\mathcal R$ is the Ricci scalar, $X=-\partial_\mu\phi\,\partial^\mu\phi/2$,
and $F_d=-F_{\mu\nu}F^{\mu\nu}/4$ is the invariant of a dark $U(1)$ field. The scalar and the dark electric field
support the static, spherically symmetric solution
\begin{equation}\label{eq:metric}
ds^2=-f(r)\,dt^2+\frac{dr^2}{h(r)}+r^2\left(d\theta^2+\sin^2\theta\,d\varphi^2\right).
\end{equation}
Here $r$ is the areal radius and $t$ is normalized to proper time at infinity. The coupling $\mu(\phi)$ can be
reconstructed by prescribing the ratio $N=f/h$~\cite{DeFelice:2024ops,DeFelice:2025eco}. With $N_0\equiv N(0)$, we
use the regular family
\begin{equation}\label{eq:N}
N(r)=\left(\frac{r^4+\sqrt{N_0}\,r_0^4}{r^4+r_0^4}\right)^2,\qquad 0<N_0<1,
\end{equation}
where $r_0$ is a transition scale. It does not mark a material surface; the supporting fields extend beyond it.

The asymptotic mass of this solution is
\begin{equation}\label{eq:mass}
M=\frac{\pi\left(1-\sqrt{N_0}\right)}{2\sqrt2}\,r_0,\qquad R\equiv\frac rM,\qquad d\equiv\frac M{r_0}.
\end{equation}
We use $M$ as the unit of length and time throughout. To express the metric in this convention, define
$s=\sqrt{N_0}$ and
\begin{align}
S(R)&=\frac{(dR)^4+s}{1+(dR)^4},\nonumber\\
Y(R)&=R-\frac{1-s}{d}\int_0^{dR}\frac{du}{1+u^4}.\label{eq:SY}
\end{align}
Then $Y'=S$ and the exact metric functions are
\begin{equation}\label{eq:fh}
f(R)=\left(\frac YR\right)^2,\qquad h(R)=\left(\frac Y{RS}\right)^2,
\end{equation}
where a prime denotes $d/dR$. At large radius,
\begin{equation}\label{eq:asym}
f,\ h=1-\frac2R+\frac1{R^2}+O(R^{-4}).
\end{equation}
In areal coordinates, the $2M/r$ coefficient in the asymptotic spatial metric identifies $M$ as the
Arnowitt--Deser--Misner (ADM) mass. The time component has the same mass normalization. The first three terms
coincide with the extremal Reissner--Nordstr\"om metric, although the interior geometry is
regular~\cite{DeFelice:2025eco,DeFelice:2026lr}.

At the centre, $f=N_0+O(R^4)$ and $h=1+O(R^4)$; the curvature is finite and tends to zero there\chg{
(Sec.~\ref{sec:curv})}. Since $S>0$ and $Y(0)=0$, both metric functions are positive for $R>0$. Moreover, $f$
increases monotonically from $N_0$ to unity. Thus the geometry has no horizon, and $\sqrt{N_0}$ is the central
redshift factor. Varying $N_0$ changes both this redshift and the shape of the background; the reconstructed
coupling need not be the same along this family. The electrically supported branch has no ghost, Laplacian, or
strong-coupling pathology in the local perturbative analysis of Ref.~\cite{DeFelice:2025eco}. This local result
does not establish global mode or nonlinear stability.

\subsection{Selecting backgrounds without light rings}\label{sec:lr}

To ask whether charged-particle chaos requires a light ring, we first identify the domain where no null circular
orbit exists. Define the logarithmic lapse slope
\begin{equation}\label{eq:p}
p(R)\equiv\frac{Rf'}{2f}=\frac{RS}{Y}-1.
\end{equation}
A light ring is an extremum of $f/r^2$, so its radius satisfies
\begin{equation}\label{eq:LRcond}
p=1,\qquad\text{equivalently}\qquad RS-2Y=0.
\end{equation}
At the merger of a stable and an unstable light ring, this equation has a double root. Solving $RS-2Y=0$ together
with $RS'-S=0$ gives
\begin{equation}\label{eq:LR}
N_{0,\rm LR}=0.0416252,\qquad R_{\rm LR}=1.32283,
\end{equation}
in agreement with Ref.~\cite{DeFelice:2026lr}. For this analytic family, $0<N_0<N_{0,\rm LR}$ admits a stable inner
and an unstable outer light ring, whereas $N_{0,\rm LR}<N_0<1$ admits neither.

\begin{figure*}[t]
\centering
\includegraphics[width=\textwidth]{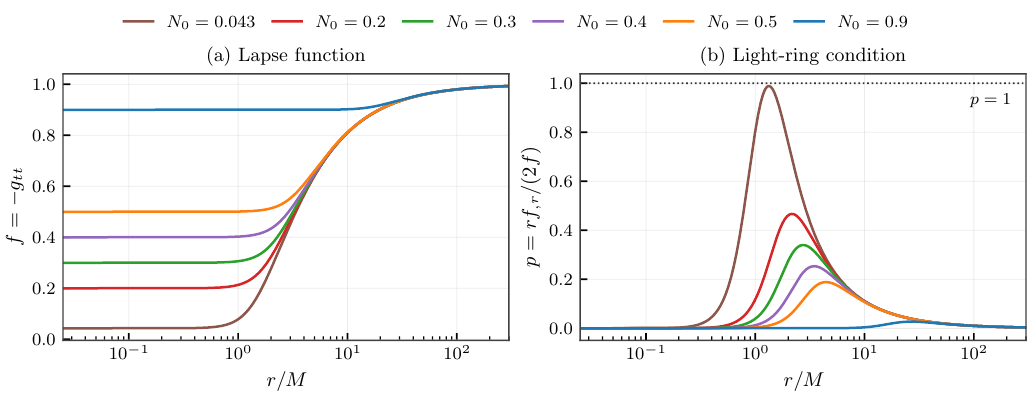}
\caption{The six ESM backgrounds in Eq.~\eqref{eq:six}, compared at fixed ADM mass $M$. Left: the lapse $f$.
Right: its logarithmic slope $p=Rf'/(2f)$. A light ring requires $p=1$; none of the selected backgrounds reaches
that value.}
\label{fig:bg}
\end{figure*}

We study six backgrounds,
\begin{equation}\label{eq:six}
N_0=0.043,\ 0.2,\ 0.3,\ 0.4,\ 0.5,\ 0.9.
\end{equation}
The first samples a deep well close to the light-ring boundary, with $p_{\max}\simeq0.98848<1$. The four
intermediate values sample moderate wells, while $N_0=0.9$ provides a shallow-well comparison. All six are light-ring
free, as illustrated in Fig.~\ref{fig:bg}. This selection isolates particle dynamics without assuming that the
absence of light rings is a sufficient condition for stability of the background.

\subsection{\chgsec{Curvature}}\label{sec:curv}

\chg{The functions $f$ and $h$ depend on the coordinates; a measure of how strongly spacetime is curved that does
not is the Kretschmann scalar $K=R_{abcd}R^{abcd}$~\cite{Cherubini:2002gen}. In the orthonormal frame of a static
observer the Riemann tensor of Eq.~\eqref{eq:metric} has four independent components. For this family, multiplied
by $r^2$, they depend only on the slope $p$ of Eq.~\eqref{eq:p} and on
\begin{equation}\label{eq:sigma}
\sigma\equiv\frac R{2N}\frac{dN}{dR}=\frac{4(1-s)(dR)^4}{\left[(dR)^4+s\right]\left[1+(dR)^4\right]},
\end{equation}
which is nonzero only where the scalar field has a gradient. Using $d(R\sqrt f)/dR=Y'=S=\sqrt N$, one finds
$h=(1+p)^{-2}$ and (Appendix~\ref{app:curvature})
\begin{equation}\label{eq:Kpsigma}
K r^4=\frac{4\left[2p^4+2(6+\sigma)p^2-8\sigma p+3\sigma^2\right]}{(1+p)^4}.
\end{equation}
Near the centre $K\propto r^4$, so the centre is locally flat; far away $K\simeq48M^2/r^6$, as for the extremal
Reissner--Nordstr\"om exterior.}\why{C3}

\begin{figure}[t]
\centering
\includegraphics[width=\columnwidth]{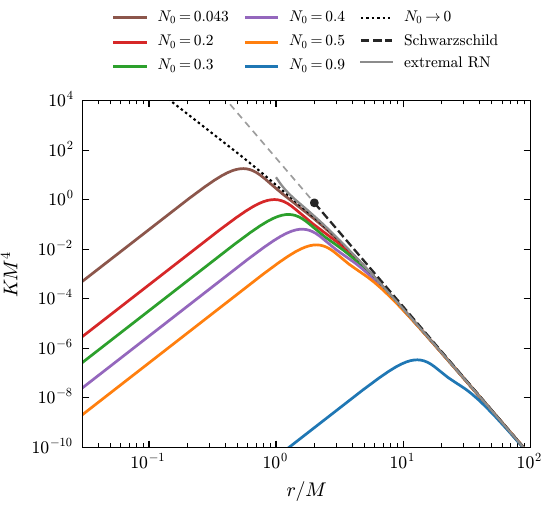}
\caption{\chg{Kretschmann scalar $KM^4$ against $r/M$ for the six backgrounds of Eq.~\eqref{eq:six}, the singular
limit $N_0\to0$ (dotted), and black holes of the same mass: Schwarzschild (dashed; the dot marks the horizon,
where $KM^4=3/4$; lighter inside it) and extremal Reissner--Nordstr\"om (grey, outside the horizon). Each ESM curve
vanishes at the centre and has a single maximum inside the object, which grows and moves inwards as $N_0$
decreases.}\why{C3}}
\label{fig:curv}
\end{figure}

\chg{Figure~\ref{fig:curv} shows $KM^4$ for the six backgrounds, and Table~\ref{tab:props} lists its maximum. The
maximum grows rapidly as $N_0$ decreases, from $K_{\max}M^4\simeq3.4\times10^{-7}$ at $N_0=0.9$ to $1.0$ at
$N_0=0.2$ and $18$ at $N_0=0.043$. It exceeds the value at the horizon of a Schwarzschild black hole of the same mass,
$KM^4=3/4$, for $N_0\lesssim0.22$; at $N_0=0.043$ it is about 24 times larger. At every radius, however, the
% ADF
%curvature of an ESM object is smaller than that of the Schwarzschild black hole. Splitting $K$ into its tidal
%(Weyl) part and the part fixed by the matter through the Ricci tensor, $K=C_{abcd}C^{abcd}+2R_{ab}R^{ab}-R^2/3$, the
%tidal part is only about $5\%$ of $K$ at the maximum for all six backgrounds, and the maximum lies close to the
curvature of an ESM object is smaller than that of the Schwarzschild black hole. Splitting $K$ into its Weyl part and the part fixed by the matter through the Ricci tensor, $K=C_{abcd}C^{abcd}+2R_{ab}R^{ab}-\mathcal R^2/3$, the Weyl part is only about $5\%$ of $K$ at the maximum for all six backgrounds, and the maximum lies close to the}
radius where the energy density of the fields is largest. For $N_0\to0$ the maximum grows as $N_0^{-1/2}$, and the
limit $N_0=0$ has
a curvature singularity at the centre, $K\simeq4.81/r^4$ (dotted curve); as stated above, no result of this paper
relies on that limit.\why{C3}

%%%%%%%%%%%%%%%%%%%%%%%%%%%%%%%%%%%%%%%%%%%%%%%%%%%%%%%%%%%%%%%%%%%%%%%%%%%%%%%%%%%%%%%%%%%%%%%%%%%%%%%%%%%%%
\section{The external magnetic field}\label{sec:field}

The particle couples to an ordinary electromagnetic field distinct from the dark field supporting the geometry. We
assume negligible mixing between the two sectors and negligible electromagnetic backreaction on the metric. An
asymptotically uniform magnetic field of strength $\Binf$ is understood as a local approximation to a field
supplied by distant sources; it is not an asymptotically flat solution with the magnetic stress included. The
approximation requires a weak field over the entire orbital region, as well as $\Binf M\ll1$ on the mass scale.

For a stationary axisymmetric field aligned with the polar axis, write
\begin{equation}\label{eq:A}
A_\mu dx^\mu=a(r)\sin^2\theta\,d\varphi,\qquad \mathcal A(R)\equiv\frac{a(r)}{\Binf M^2}.
\end{equation}
The source-free Maxwell equation reduces to~\cite{Wald:1974np,Bicak:1980du}
\begin{equation}\label{eq:maxwell}
(P\mathcal A')'-\frac{2S}{R^2}\,\mathcal A=0,\qquad P\equiv\sqrt{fh}=\frac{Y^2}{R^2S}.
\end{equation}
The regular central solution behaves as $\mathcal A\propto R^2$; the independent $R^{-1}$ branch is singular and is
excluded. We fix the remaining normalization by
\begin{equation}\label{eq:norm}
\frac{\mathcal A}{R^2}\longrightarrow\frac12\qquad(R\longrightarrow\infty).
\end{equation}
The solution is unique: a difference $w$ of two normalized regular solutions would decay at infinity, and
integration of its homogeneous equation gives $\int_0^\infty[P(w')^2+2Sw^2/R^2]\,dR=0$. For this nonvacuum geometry,
the uniform flat-space potential $\mathcal A=R^2/2$ does not satisfy Eq.~\eqref{eq:maxwell}; the radial profile must
therefore be solved on the ESM background.

\chg{This is the potential of Wald's solution for the Schwarzschild black hole~\cite{Wald:1974np}. Inserting it into
Eq.~\eqref{eq:maxwell} leaves the residual
\begin{equation}\label{eq:RB}
\mathcal R_B\equiv(RP)'-S=-\frac{(Y-RS)^2}{R^2S}-\frac{Y^2S'}{RS^2},
\end{equation}
where $Y'=S$ was used. For $0<N_0<1$ one has $S'>0$, so both terms are negative and $\mathcal R_B<0$ at every finite
radius: the failure is exact, not numerical. The residual vanishes in flat space and in the Schwarzschild spacetime,
as it should. Relative to the term $S$ of Eq.~\eqref{eq:maxwell}, the mismatch peaks inside the transition
region, at $r\simeq(0.7$--$1.0)\,r_0$, where it reaches $5\%$, $28\%$, $35\%$, $43\%$, $52\%$ and $72\%$ for
$N_0=0.9$, $0.5$, $0.4$, $0.3$, $0.2$ and $0.043$ (Table~\ref{tab:props}). Keeping the Wald form would amount to adding an azimuthal current inside the
object.}\why{C4}

\begin{figure*}[t]
\centering
\includegraphics[width=\textwidth]{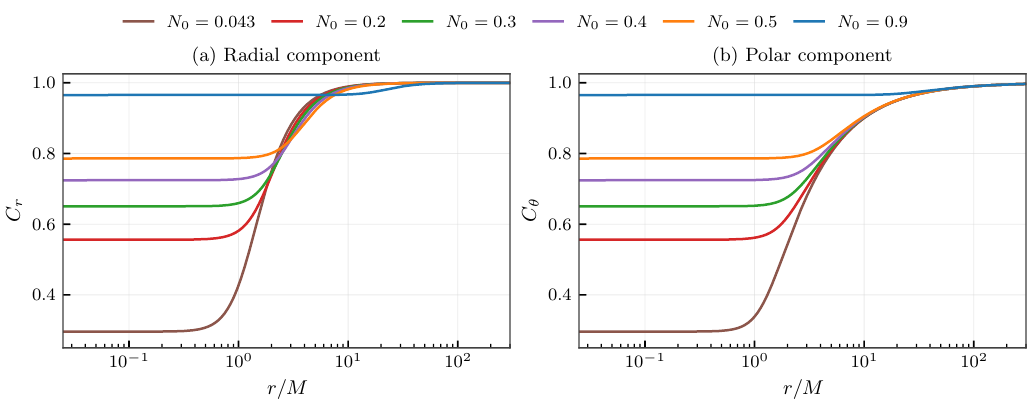}
\caption{The regular magnetic test field for the six selected backgrounds. Left: the radial factor $C_r$. Right:
the polar factor $C_\theta$, both defined in Eq.~\eqref{eq:Cfactors}. The factors approach $B_c/\Binf$ at the
centre and unity at infinity.}
\label{fig:field}
\end{figure*}

We integrate the regular branch and normalize its asymptotic growing mode. The construction and interpolation used
for the orbital equations are specified in Appendix~\ref{app:field}. At large radius,
\begin{equation}\label{eq:Alarge}
\mathcal A(R)=\frac12\left(R^2-1\right)+\frac{\mu_B}{\Binf M^3R}+O(R^{-2}),
\end{equation}
where $\mu_B$ is the induced magnetic dipole moment. The magnetic field measured in the orthonormal frame of a static
observer is
\begin{align}\label{eq:Cfactors}
B^{\hat r}&=\Binf\,C_r\cos\theta,& C_r&=\frac{2\mathcal A}{R^2},\nonumber\\
B^{\hat\theta}&=-\Binf\,C_\theta\sin\theta,& C_\theta&=\frac{\sqrt h\,\mathcal A'}R.
\end{align}
Both factors approach the same finite value $B_c/\Binf$ at the centre, so the central field is locally uniform. They
approach unity at infinity. Figure~\ref{fig:field} displays their radial profiles: the field is weaker inside the
object and becomes increasingly nonuniform across its transition region as $N_0$ decreases. \chg{At the centre
$B_c/\Binf=0.965$, $0.786$, $0.724$, $0.650$, $0.556$ and $0.296$ for $N_0=0.9$, $0.5$, $0.4$, $0.3$, $0.2$ and
$0.043$: in the near-threshold background the central field is less than a third of its asymptotic
value.}\why{C4}

\begin{table}[t]
\caption{\chg{The six backgrounds: compactness $d=M/r_0$, largest logarithmic lapse slope $p_{\max}$ (a light ring
needs $p=1$), maximum of the Kretschmann scalar and its position, central field $B_c/\Binf$, and the largest
relative mismatch $|\mathcal R_B|/S$ of the Wald potential, Eq.~\eqref{eq:RB}. The Schwarzschild horizon value is
$KM^4=0.75$.}\why{C3,\,C4}}
\label{tab:props}
\begin{ruledtabular}
\begin{tabular}{ccccccc}
\chg{$N_0$} & \chg{$d$} & \chg{$p_{\max}$} & \chg{$K_{\max}M^4$} & \chg{$r_{\max}/M$} & \chg{$B_c/\Binf$} & \chg{$|\mathcal R_B|/S$}\\
\hline
\chg{0.043} & \chg{0.880} & \chg{0.988} & \chg{18.1} & \chg{0.55} & \chg{0.296} & \chg{$72\%$}\\
\chg{0.2} & \chg{0.614} & \chg{0.467} & \chg{1.02} & \chg{0.97} & \chg{0.556} & \chg{$52\%$}\\
\chg{0.3} & \chg{0.502} & \chg{0.340} & \chg{0.255} & \chg{1.25} & \chg{0.650} & \chg{$43\%$}\\
\chg{0.4} & \chg{0.408} & \chg{0.254} & \chg{0.0646} & \chg{1.60} & \chg{0.724} & \chg{$35\%$}\\
\chg{0.5} & \chg{0.325} & \chg{0.189} & \chg{0.0150} & \chg{2.07} & \chg{0.786} & \chg{$28\%$}\\
\chg{0.9} & \chg{0.057} & \chg{0.027} & \chg{$3.4\times10^{-7}$} & \chg{12.9} & \chg{0.965} & \chg{$5\%$}
\end{tabular}
\end{ruledtabular}
\end{table}

%%%%%%%%%%%%%%%%%%%%%%%%%%%%%%%%%%%%%%%%%%%%%%%%%%%%%%%%%%%%%%%%%%%%%%%%%%%%%%%%%%%%%%%%%%%%%%%%%%%%%%%%%%%%%
\section{Charged-particle dynamics}\label{sec:dynamics}

\subsection{Hamiltonian and dimensionless parameters}

Consider a particle of rest mass $m$ and ordinary electric charge $q$, with no dark charge. Its mass-shell equation
is $g^{\mu\nu}(p_\mu-qA_\mu)(p_\nu-qA_\nu)=-m^2$. Stationarity and axisymmetry conserve the energy $E=-p_t$ and
canonical angular momentum $L=p_\varphi$. We introduce mass-normalized variables
\begin{align}\label{eq:vars}
T&=\frac tM,& P_r&=\frac{p_r}m,& \Pi_\theta&=\frac{p_\theta}{mM},\nonumber\\
\eps&=\frac Em,& \ell&=\frac L{mM},& b&=\frac{q\Binf M}m.
\end{align}
Solving the mass-shell equation for the positive energy gives the Hamiltonian generating evolution in $T$,
\begin{equation}\label{eq:H}
\mathcal H\equiv\frac Hm=\sqrt{f\left[1+hP_r^2+\frac{\Pi_\theta^2}{R^2}+\frac{\Lambda^2}{R^2\sin^2\theta}\right]},
\end{equation}
where
\begin{equation}\label{eq:Lambda}
\Lambda(R,\theta)=\ell-b\,\mathcal A(R)\sin^2\theta.
\end{equation}
Hamilton's equations act on the canonical pairs $(R,P_r)$ and $(\theta,\Pi_\theta)$, with $\mathcal H=\eps$ on an
orbit. The quantity $\Lambda$ is the mechanical azimuthal angular momentum in units of $mM$; $\ell$ is its conserved
canonical counterpart.

With $\omega_c\equiv|q\Binf|/m$, the parameter $|b|=\omega_cM$ measures the reference cyclotron angular frequency
in mass units. It depends on $q/m$, so appreciable magnetic effects on the particle are compatible with negligible
field backreaction~\cite{Frolov:2010mi}. Radiation reaction, collisions, and collective plasma effects are omitted.
At $b=0$, the additional conserved total angular momentum makes the spherical geodesic problem integrable. A nonzero
axial field breaks that spherical symmetry and allows nonintegrable motion in the reduced two-degree-of-freedom
system~\cite{Kopacek:2010yr,Stuchlik:2015nlt}.

\subsection{Allowed regions and bound motion}\label{sec:allowed}

Before selecting initial conditions, we determine where real momenta exist at a chosen energy. Setting the
meridional momenta to zero in Eq.~\eqref{eq:H} defines the dimensionless effective potential
\begin{equation}\label{eq:V}
V(R,\theta)\equiv\frac{U_{\rm eff}}m=\sqrt{f\left[1+\frac{\Lambda^2}{R^2\sin^2\theta}\right]}.
\end{equation}
The allowed configuration region is $V\le\eps$. At its boundary, $V=\eps$, both meridional momenta vanish. This
boundary does not specify which allowed points a particular orbit actually visits. In particular,
Eq.~\eqref{eq:H} implies the useful bound
\begin{equation}\label{eq:bound}
N_0\le f[R(T)]\le\eps^2.
\end{equation}
The energy measured by a static observer is $m\gamma$, with $\gamma=\eps/\sqrt f\ge1$. Thus Eq.~\eqref{eq:bound}
states that the redshifted rest energy cannot exceed the conserved energy. Because $f$ increases to one, $\eps<1$
confines the motion inside the finite radius satisfying $f(R_{\max})=\eps^2$.

\begin{figure*}[t]
\centering
\includegraphics[width=\textwidth]{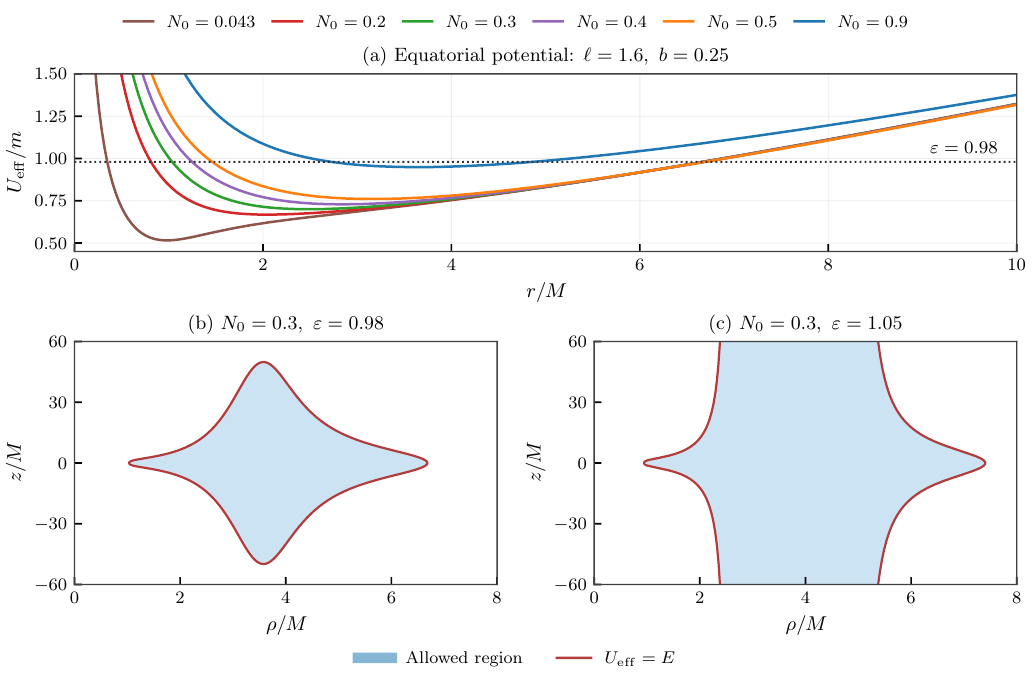}
\caption{The effective potential at $\ell=1.6$ and $b=0.25$. Top: the equatorial potential $V(R,\pi/2)$ for the six
selected backgrounds; intersections with $\eps=0.98$ delimit the allowed equatorial intervals. Bottom: allowed
meridional regions $V\le\eps$ at $N_0=0.3$, for $\eps=0.98$ (left) and $1.05$ (right). Here $\rho/M=R\sin\theta$
and $z/M=R\cos\theta$; the horizontal and vertical axes use different scales. Below the escape energy the allowed
region is closed; above $\eps=1$ it opens along the magnetic field.}
\label{fig:potential}
\end{figure*}

The magnetic field also confines transverse motion. Far from the object, minimizing the potential over cylindrical
radius gives the escape energy
\begin{equation}\label{eq:esc}
\eps_{\rm esc}^2=1+|b\ell|-b\ell.
\end{equation}
For the same-sign parameters used in the main ensembles, $\eps_{\rm esc}=1$~\cite{Stuchlik:2015nlt}. Increasing the
energy therefore expands the allowed region from a closed lobe to a channel along the magnetic field.
Figure~\ref{fig:potential} shows the equatorial potential and meridional allowed regions. We use $\eps=0.98$ for the
dynamical comparisons, ensuring bound motion.

At fixed $N_0$, $\eps$, $\ell$, and $b$, changing $M$ rescales lengths and times without changing these
dimensionless equations. A size scan with fixed dimensional $E$, $L$, $m$, $q$, and $\Binf$ instead changes
$\ell\propto M^{-1}$ and $b\propto M$. These are different physical comparisons. In all cases, the potential and the
particular initial state determine which part of the bound~\eqref{eq:bound} is explored.

%%%%%%%%%%%%%%%%%%%%%%%%%%%%%%%%%%%%%%%%%%%%%%%%%%%%%%%%%%%%%%%%%%%%%%%%%%%%%%%%%%%%%%%%%%%%%%%%%%%%%%%%%%%%%
\section{Numerical method and chaos diagnostics}\label{sec:method}

\subsection{Comparison and initial states}\label{sec:initial}

We compare the six backgrounds in Eq.~\eqref{eq:six} at fixed ADM mass and
\begin{equation}\label{eq:params}
\eps=0.98,\qquad\ell=1.6,\qquad b=0.25.
\end{equation}
For each background, the equatorial effective potential determines the connected allowed interval
$[R_{\rm in},R_{\rm out}]$ used in the calculation. We place eight initial states inside it,
\begin{equation}\label{eq:seeds}
R_k=R_{\rm in}+\frac k9\left(R_{\rm out}-R_{\rm in}\right),\qquad k=1,\dots,8,
\end{equation}
with $\theta=\pi/2$ and $P_r=0$. The positive polar momentum follows from the energy constraint,
\begin{equation}\label{eq:Ptheta}
\Pi_{\theta,k}=R_k\sqrt{\frac{\eps^2}{f(R_k)}-1-\frac{[\ell-b\mathcal A(R_k)]^2}{R_k^2}}.
\end{equation}
These states are matched by their fractional position inside the allowed interval, not by equal local velocities or
equal radii. They sample a line in the Poincar\'e section and do not define an area-weighted distribution on that
section. \chg{In the figures, ``seed $k$'' denotes the initial state $k$ of Eq.~\eqref{eq:seeds}.}\why{C15}

Each full initial vector is fixed before the numerical refinement. The two configurations use exactly the same
vectors without reprojecting them onto a modified numerical energy surface. There are therefore 48 physical initial
states and 96 integrations, all with target $T=t/M=60000$. The common phase-space coordinates and Euclidean
perturbation norm are
\begin{equation}\label{eq:norm2}
z=(R,\theta,P_r,\Pi_\theta),\qquad\|\delta z\|^2=\sum_{i=1}^4(\delta z_i)^2.
\end{equation}
Fixing this convention prevents a background-dependent change of units from entering the finite-time comparison.

\subsection{Sections and tangent evolution}\label{sec:diagnostics}

An orbit on the fixed-energy surface is represented by its intersections with $\theta=\pi/2$, $\Pi_\theta>0$. We
record $(R,P_r)$ at each crossing, excluding the initial point. Quasiperiodic motion usually traces invariant curves,
whereas a chaotic orbit can populate a two-dimensional part of the section~\cite{Lichtenberg:1992,Contopoulos:2002}.
To distinguish these behaviors over a finite observation time, we supplement the sections with the evolution of
infinitesimal deviations.

Let $F_T=dz/dT=\Omega\nabla\mathcal H$ be the coordinate-time flow, where $\Omega$ is the canonical symplectic matrix
for the two pairs $(R,P_r)$ and $(\theta,\Pi_\theta)$, and let $J_T=DF_T$ be its Jacobian. A deviation obeys
$dw/dT=J_Tw$. To accumulate its growth without overflow, we evolve a unit vector $u=w/\|w\|$ and its logarithmic
amplification $s$:
\begin{equation}\label{eq:unitvec}
\frac{du}{dT}=J_Tu-(u\cdot J_Tu)\,u,\qquad\frac{ds}{dT}=u\cdot J_Tu.
\end{equation}
The two initial directions are the normalized vectors $(1,0,0,1)$ and $(1,1,0,0)$. They are normalized separately,
without orthogonalizing the pair. Their generalized alignment index is~\citeadd{Skokos:2007gali,Skokos:2016sali}{Skokos:2001}
\begin{equation}\label{eq:gali}
\GALI=\|u_1\wedge u_2\|.
\end{equation}
For generic chaotic motion it decreases exponentially with the difference between the two largest asymptotic
Lyapunov exponents\chg{~\cite{Oseledec:1968,Benettin:1976zz,Benettin:1980,Skokos:2010lce}}. On a generic nonresonant
two-torus it remains nonzero; periodic orbits and special deviation directions require separate care. We record an
alignment flag when $\GALI<10^{-8}$. A flag is interpreted jointly with the sections and stretching rates, and values
at the floating-point floor are not used to estimate a late-time decay slope.

Particle proper time supplies a complementary clock. Since $A_t=0$, the energy equation gives $d\tau/dt=f/\eps$.
Define $U=\tau/M$. The full phase-space proper-time flow and its Jacobian are
\begin{align}\label{eq:Uflow}
F_U&=aF_T,\qquad a=\frac{\mathcal H}f,\nonumber\\
J_U&=aJ_T+F_T\otimes\nabla a,\qquad\nabla a=\frac{\nabla\mathcal H}f-\frac{\mathcal H\nabla f}{f^2}.
\end{align}
The derivative is taken before setting $\mathcal H=\eps$ on the reference orbit. One reference trajectory carries both
tangent systems: with $T$ as integration variable, $dw_t/dT=J_Tw_t$ and $dw_\tau/dT=(J_U/a)w_\tau$. The normalization
procedure in Eq.~\eqref{eq:unitvec} is applied to each system. We denote the growth logarithms of the first initial
deviation by $s_t$ and $s_\tau$; the second deviation supplies the independent direction needed for $\GALI$.

The cumulative estimates reported below are
\begin{equation}\label{eq:rates}
M\lt(T)=\frac{s_t(T)}T,\qquad M\ltau(T)=\frac{s_\tau(T)}{U(T)}.
\end{equation}
The superscript ``dir'' denotes the directly evolved proper-time tangent flow. Dividing $s_t$ by $\tau$ would instead
only change the clock normalization of the coordinate-time growth. Because $a$ depends on phase-space position, that
operation does not reproduce Eq.~\eqref{eq:Uflow}. For bounded trajectories and a convergent positive mean clock
rate, asymptotic exponents obey the time-reparametrization law~\cite{Motter:2003jm,Motter:2009}; the finite-time
estimates need not obey that relation. They are generic-direction growth estimates, not the maximum singular-value
amplification over a prescribed finite interval. A positive finite-time value alone is insufficient to establish
chaos, since regular shear can also yield slow transient growth.

The reparametrization law takes a simple form here. Integrating $d\tau/dt=f/\eps$ along the orbit gives
% ADF
%$U=T\avg f_t/\eps$, where $\avg f_t$ is the coordinate-time average of $f$, so for bounded orbits with
%$\avg f_t>0$
 $U(T)=T\avg f_{t,T}/\eps$, where $\avg f_{t,T}=T^{-1}\int_0^T f[R(T')]\,dT'$ is the finite-time average.
If this average converges to $\bar f_t>0$ and the asymptotic exponents exist, then
\begin{equation}\label{eq:clock}
%\lambda_\tau=\frac{\eps}{\avg f_t}\,\lambda_t,\qquad\frac1\eps\le\frac{\lambda_\tau}{\lambda_t}\le\frac\eps{N_0},
%\end{equation}
% ADF
% where the bounds follow from Eq.~\eqref{eq:bound}. The proper-time rate is therefore always the larger one, and much
% larger when the orbit spends a long time deep in the well, where clocks run slow. In Table~\ref{tab:six} the direct
% proper-time medians exceed the coordinate-time ones by $23$--$50\%$. The corresponding mean clock rates,
% $\avg f_t\approx0.65$--$0.80$, are in line with the time averages of $f$ measured along the orbits with the
% Mathematica code of Sec.~\ref{sec:integration} ($0.74$--$0.80$ for $N_0=0.2$--$0.5$).}\why{C5}
\lambda_\tau=\frac{\eps}{\bar f_t}\,\lambda_t,\qquad\frac1\eps\le\frac{\lambda_\tau}{\lambda_t}\le\frac\eps{N_0},
\end{equation}
where the ratio bounds assume $\lambda_t>0$ and follow from Eq.~\eqref{eq:bound}; if $\lambda_t=0$, both exponents
vanish. For $\eps<1$, a positive asymptotic proper-time exponent is therefore larger than its coordinate-time
counterpart, with a larger factor for orbits spending more time deep in the well. In Table~\ref{tab:six}, the direct
proper-time medians exceed the coordinate-time ones by $23$--$50\%$ for the five deeper wells, and by about $6\%$ at
$N_0=0.9$. These finite-time medians need not obey Eq.~\eqref{eq:clock}, and their ratio does not determine an orbital
average of $f$. The Mathematica code of Sec.~\ref{sec:integration} measures finite-time averages of $f$ in the range
$0.74$--$0.80$ for $N_0=0.2$--$0.5$.

\subsection{Integration and consistency criteria}\label{sec:integration}

We integrate the reference orbit, deviations, growth logarithms, and proper time using the adaptive ninth-order
Verner method Vern9\chg{~\cite{Verner:2010rk}} in Julia\chg{~\cite{Bezanson:2017julia}}.\why{C6}
\chg{Table~\ref{tab:config} in Appendix~\ref{app:numerics}} specifies the baseline and refined numerical
configurations. The regular magnetic profile is tabulated on a logarithmic radial grid over $10^{-6}/d\le R\le10^3/d$.
A quintic $C^2$ Hermite interpolant and its actual derivatives enter both the Hamiltonian and its Hessian, as
described in Appendix~\ref{app:field}. The numerical refinement changes the field grid, field tolerances, orbital
tolerances, and maximum step together; it tests their combined effect. Output is sampled every $5M$, and section
crossings are located as events.

To separate sustained late-time growth from the accumulated early transient, we also calculate rates over successive
windows. At common coordinate endpoints $t_1$, $t_2$, they are
\begin{align}\label{eq:windows}
\widehat\lambda_{t,[1,2]}&=\frac{s_t(t_2)-s_t(t_1)}{t_2-t_1},\nonumber\\
\widehat\lambda^{\rm dir}_{\tau,[1,2]}&=\frac{s_\tau(t_2)-s_\tau(t_1)}{\tau(t_2)-\tau(t_1)}.
\end{align}
The proper-time denominator uses each orbit's actual elapsed proper time between the same coordinate endpoints.
Medians are formed after evaluating these rates for each of the eight states; no state is removed because of its
alignment behavior or rate variation.

% ADF
%The acceptance criteria and implementation checks are given in Appendix~\ref{app:numerics}. In short, every integration conserves the Hamiltonian to better than $10^{-8}$; for the five deeper
The acceptance criteria and implementation checks are given in Appendix~\ref{app:numerics}. In short, every paired Julia integration conserves the Hamiltonian to better than $10^{-8}$; for the five deeper
wells the baseline and refined medians must agree within $5\%$ at $T=60000$, and the medians over the last two
windows within $10\%$.

\chg{Two further codes provide independent checks. A Mathematica code integrates the same equations with an
adaptive explicit eighth-order Runge--Kutta method~\cite{Hairer:1993ode}, the exact Jacobian and the same initial
states, records sections to $t=2\times10^4M$ and $\GALI$ to $1.2\times10^4M$, and uses the same alignment threshold;
representative orbits were checked with a symplectic Gauss--Legendre method~\cite{Hairer:2006gni}. It measures
deviations with $r/r_0$ instead of $r/M$, so its finite-time rates are comparable with, but not identical to, those
of the Julia code. A C code with a
fixed-step fourth-order Runge--Kutta integrator computes the exponent with the two-trajectory
method~\cite{Wolf:1985,Wu:2006rx}. Appendix~\ref{app:numerics} summarizes their agreement with the Julia code.}\why{C6}

%%%%%%%%%%%%%%%%%%%%%%%%%%%%%%%%%%%%%%%%%%%%%%%%%%%%%%%%%%%%%%%%%%%%%%%%%%%%%%%%%%%%%%%%%%%%%%%%%%%%%%%%%%%%%
\section{Orbital behavior in light-ring-free backgrounds}\label{sec:results}

\subsection{The six-background comparison}\label{sec:six}

\begin{figure*}[t]
\centering
\includegraphics[width=\textwidth]{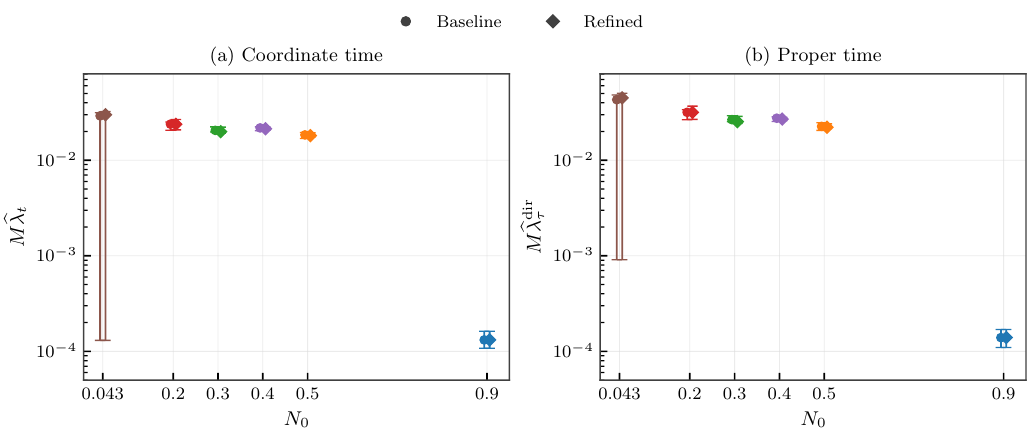}
\caption{Cumulative coordinate-time (left) and direct proper-time (right) rates at $t/M=60000$. Each marker is the
median over all eight prescribed initial states; the vertical bars span their minimum and maximum. Circles and
diamonds denote the baseline and refined calculations. The marker sets are slightly displaced horizontally for
visibility. The bars describe the spread of physical initial states, not numerical error or confidence intervals.
The wide range at $N_0=0.043$ includes both chaotic and regular-compatible trajectories.}
\label{fig:rates}
\end{figure*}

All 96 integrations reach $T=60000$. The maximum monitored relative Hamiltonian error is $1.893\times10^{-12}$, below
the prescribed bound. Table~\ref{tab:six} and Fig.~\ref{fig:rates} summarize the cumulative rates and alignment
outcomes. The four backgrounds with $N_0=0.2$, $0.3$, $0.4$, $0.5$ exhibit alignment and sustained positive
late-window growth for every selected state. The deepest sampled background, $N_0=0.043$, contains both chaotic and
regular-compatible trajectories at the same conserved particle parameters. The shallow background $N_0=0.9$ shows
much smaller and decreasing rates. We discuss the sections and time evolution below to establish the interpretation
of these statistics.

\begin{table*}[t]
\caption{The six-background comparison at $t/M=60000$. Alignment counts agree between the two clocks and both
numerical configurations. The rates are refined medians over all eight states, in units of $10^{-3}/M$. The next
two columns give cumulative-median refinement differences relative to the baseline; the last gives the largest
median change between the final two windows across both clocks and both configurations. All percentage criteria are
satisfied where applicable. At $N_0=0.9$, absolute comparisons are used instead. The displayed digits identify the
finite-time estimates and do not specify asymptotic precision.}
\label{tab:six}
\begin{ruledtabular}
\begin{tabular}{ccccccc}
 & & \multicolumn{2}{c}{Refined cumulative medians} & \multicolumn{2}{c}{Refinement difference (\%)} & Late change (\%)\\
$N_0$ & Aligned states & $10^3M\lt$ & $10^3M\ltau$ & Coordinate & Proper direct & Maximum\\
\hline
0.043 & 6/8 & 29.974 & 44.879 & 2.892 & 4.372 & 3.639\\
0.2 & 8/8 & 23.791 & 31.671 & 0.315 & 0.129 & 8.108\\
0.3 & 8/8 & 19.887 & 25.325 & 3.143 & 4.680 & 2.895\\
0.4 & 8/8 & 21.376 & 26.959 & 1.835 & 2.024 & 4.016\\
0.5 & 8/8 & 18.076 & 22.169 & 1.713 & 1.906 & 2.813\\
0.9 & 0/8 & 0.131886 & 0.139353 & -- & -- & --
\end{tabular}
\end{ruledtabular}
\end{table*}

\begin{figure*}[t]
\centering
\includegraphics[width=\textwidth]{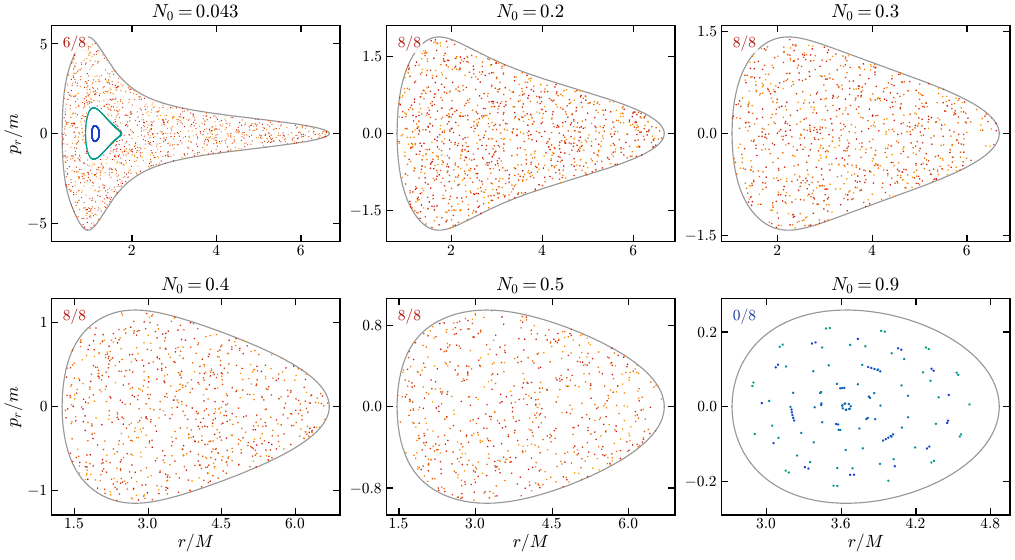}
\caption{\chg{Poincar\'e sections ($\theta=\pi/2$, $\Pi_\theta>0$) of all eight matched initial states of each
background, computed with the Mathematica code to $t=2\times10^4M$. Red and orange: orbits whose $\GALI$ falls below
$10^{-8}$ before $t=1.2\times10^4M$; blue and teal: the others. The number in each panel is the number of chaotic
orbits out of eight; the grey curve is the edge of the section, where $\Pi_\theta=0$. The classification agrees
with the Julia code for every orbit of the six backgrounds.}\why{C7}}
\label{fig:overview}
\end{figure*}

\chg{Figure~\ref{fig:overview} gives an overview of the phase space of the six backgrounds, computed independently
with the Mathematica code from the same initial states: all eight orbits of each background are drawn together and
coloured by their alignment outcome. The shallow well shows closed curves only; the four intermediate wells are
filled by scattered, chaotic crossings; and the near-threshold background shows two closed curves inside a chaotic
% ADF
%region. In mass units all six allowed regions lie within $r\simeq7M$; what differs is how deep the well is there.
region. In mass units all six equatorial allowed intervals lie within $r\simeq7M$; what differs is how deep the well is there.
The innermost allowed point has $f\simeq N_0$ in every background, from $f=0.044$ at $N_0=0.043$ to $0.900$ at
$N_0=0.9$ (Sec.~\ref{sec:depth}).}\why{C7}

\subsection{Chaotic motion in the intermediate wells}\label{sec:intermediate}

For $N_0=0.2$, $0.3$, $0.4$, $0.5$, all 32 physical initial states cross the alignment threshold in both tangent
flows and both numerical configurations. They accumulate 43590--49281$M$ of proper time and 238--484 section returns
by the final endpoint. \chg{Figure~\ref{fig:single} in Appendix~\ref{app:numerics}}\why{C11} shows four individual
sections over $t\le20000M$. Their dispersed point distributions, together with alignment and sustained stretching,
support chaotic motion in these horizonless backgrounds.

The refined cumulative coordinate-time medians lie between $0.01808/M$ and $0.02379/M$, and the direct proper-time
medians between $0.02217/M$ and $0.03167/M$. Their dependence on $N_0$ is not strictly monotone: the median at
$N_0=0.4$ exceeds that at $N_0=0.3$ for both clocks. Thus a deeper central well does not set a universal ordering of
the growth rates in the sampled ensembles.

\subsection{Coexistence close to the light-ring threshold}\label{sec:coexist}

\begin{figure*}[t]
\centering
\includegraphics[width=\textwidth]{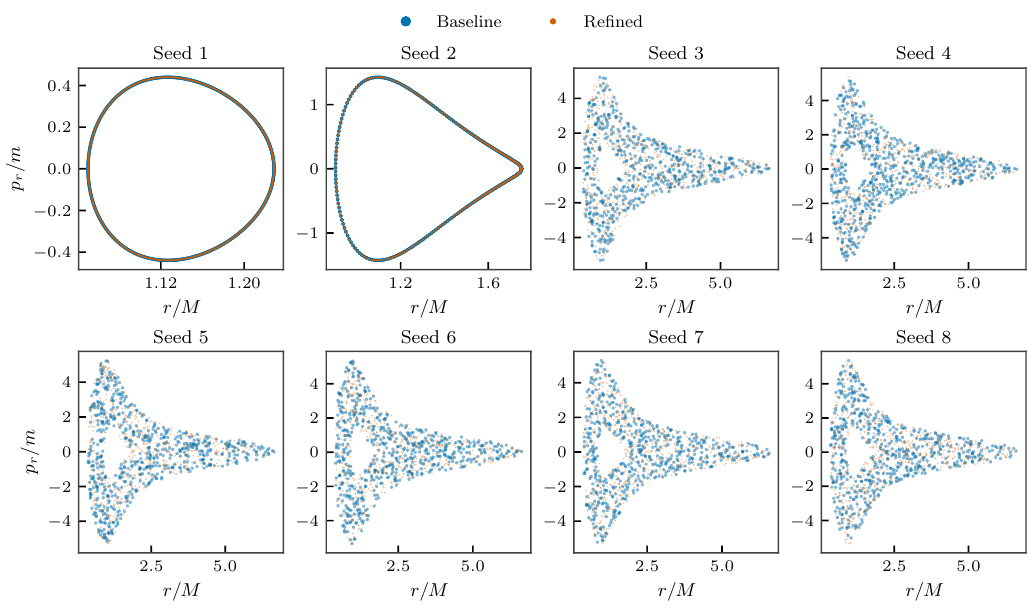}
\caption{Poincar\'e sections for all eight $N_0=0.043$ initial states through $t/M=60000$. The two numerical
configurations start from identical physical states. Seeds 1 and 2 trace closed curves; seeds 3--8 form scattered
sections. The individual point sequences of chaotic trajectories need not coincide under refinement.}
\label{fig:sec043}
\end{figure*}

At $N_0=0.043$, all states have the same background and conserved particle parameters, but their finite-time
behavior separates into two groups. Seeds 1 and 2 remain above the alignment threshold in both clocks and both
configurations. Their baseline and refined sections lie on overlapping closed curves. Seeds 3--8 cross the threshold
and populate dispersed sections (Fig.~\ref{fig:sec043}). The former are compatible with regular motion on the
observed interval, whereas the latter show chaotic signatures. The count of six chaotic-compatible states is a
property of the specified sample, not a measurement of a chaotic phase-space area fraction.

\begin{figure*}[t]
\centering
\includegraphics[width=\textwidth]{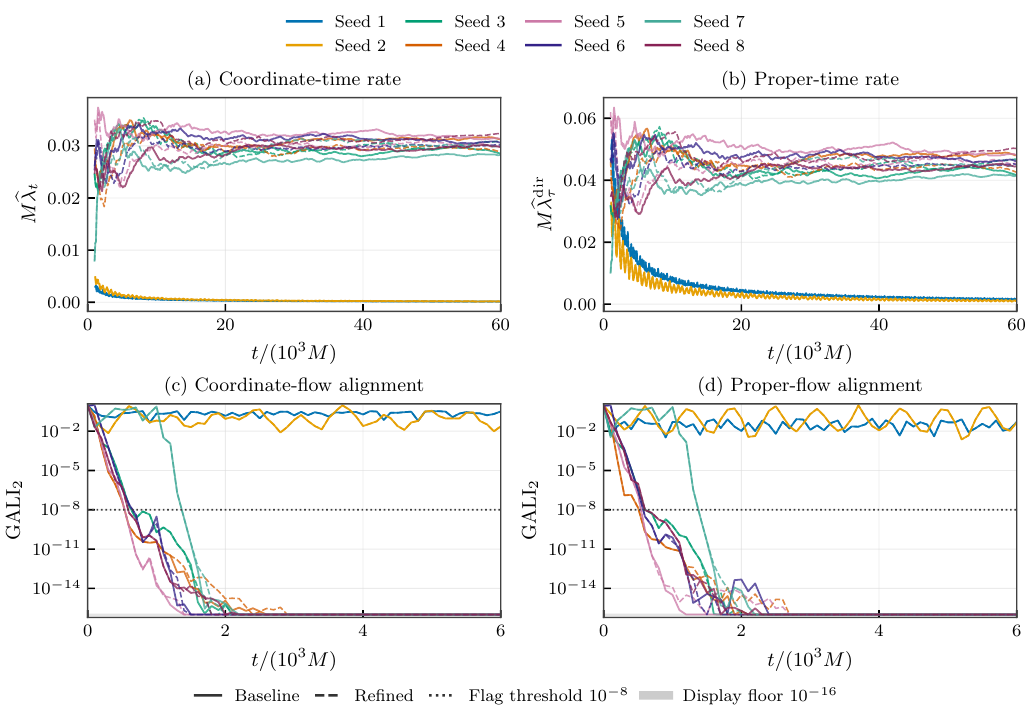}
\caption{Growth and alignment histories of the eight $N_0=0.043$ states, with common seed colors in all panels.
Upper panels: cumulative coordinate-time and direct proper-time rates over $1000\le t/M\le60000$. Lower panels: the
corresponding $\GALI$ indices over $0\le t/M\le6000$, resolving the alignment transient. The horizontal threshold is
$10^{-8}$; values below $10^{-16}$ are displayed at that numerical floor. The two rows use different time ranges.
The floor is not a physical late-time plateau.}
\label{fig:hist043}
\end{figure*}

The distinction is also visible in the time histories of Fig.~\ref{fig:hist043}. The cumulative rates of seeds 1 and
2 decline, while the other six retain much larger positive growth. For the latter, the alignment transient occurs
well before $t/M=6000$. The lower panels display that early interval, whereas the upper panels retain the longer
evolution through $60000M$ needed to judge the cumulative rates. GALI values at the displayed $10^{-16}$ floor
indicate numerical saturation rather than a resolved physical plateau.

The Mathematica code, run independently from the same initial states, gives the same split
% ADF
%[Fig.~\ref{fig:overview}, panel $N_0=0.043$]: seeds 1 and 2 are regular and seeds 3--8 chaotic, with a median
% coordinate-time rate of $0.028/M$ at $t=1.2\times10^4M$. The two regular orbits stay at $r\simeq0.9$--$1.8M$ with
% $|p_r|/m\le1.4$, and trace closed curves inside the region that the six chaotic orbits fill, which extends over
[Fig.~\ref{fig:overview}, panel $N_0=0.043$]: seeds 1 and 2 are regular-compatible and seeds 3--8 show chaotic signatures, with a median
coordinate-time rate of $0.028/M$ at $t=1.2\times10^4M$. The two regular-compatible orbits have section crossings at $r\simeq0.9$--$1.8M$ with
$|p_r|/m\lesssim1.4$, and trace closed curves inside the section region that the six chaotic orbits fill, which extends over
$0.36\lesssim r/M\lesssim6.6$. The coexistence is therefore not a property of one integrator.

This coexistence occurs above the light-ring boundary. It shows that neither $N_0$ nor the kinematic lapse bound in
Eq.~\eqref{eq:bound} suffices to classify an individual orbit. The light-ring threshold concerns uncharged null
geodesics, whereas the present trajectories are massive and magnetically coupled. The calculation establishes chaos
in a domain without light rings; it does not identify a charged-particle transition caused by that null-orbit
threshold.

\subsection{The shallow-well control}\label{sec:control}

\begin{figure*}[t]
\centering
\includegraphics[width=\textwidth]{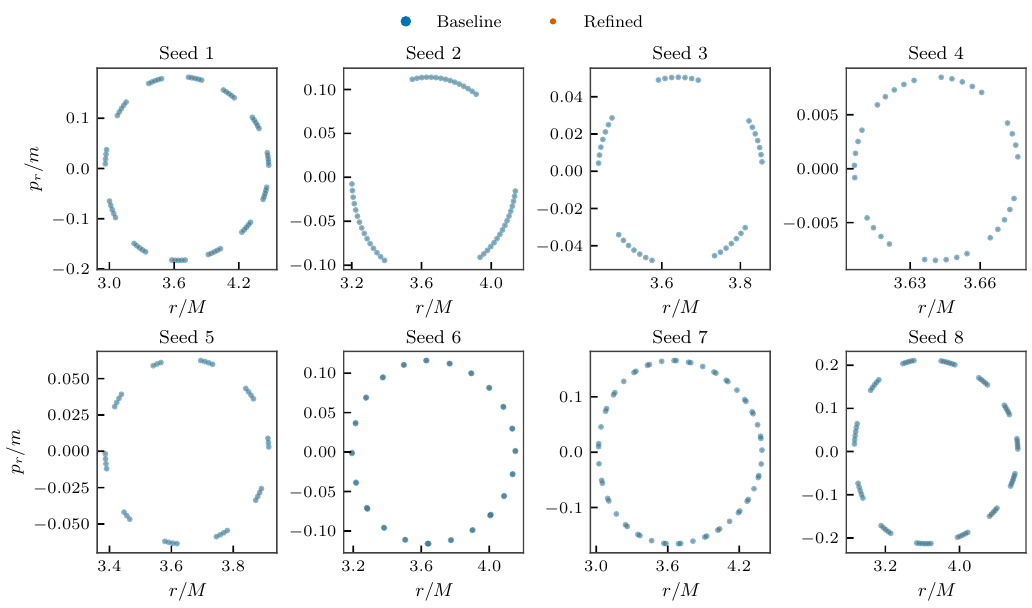}
\caption{Poincar\'e sections of the eight $N_0=0.9$ states through $t/M=60000$. Baseline and refined results nearly
overlap and form closed curves, consistent with the absence of alignment and with the decreasing finite-time rates.
There are 33--69 returns per integration.}
\label{fig:sec09}
\end{figure*}

At $N_0=0.9$, none of the eight states crosses the alignment threshold by $t/M=60000$. The baseline and refined
Poincar\'e sections nearly coincide on closed curves (Fig.~\ref{fig:sec09}), and each cumulative rate decreases
across the four comparison endpoints $t/M=12000$, $20000$, $40000$, $60000$. The coordinate-time median in the last two
windows decreases from $2.3556\times10^{-5}/M$ to $5.6133\times10^{-6}/M$; the direct proper-time median decreases from
$2.5974\times10^{-5}/M$ to $5.1053\times10^{-6}/M$. The absolute baseline/refined differences of the final cumulative
medians are $2.04\times10^{-13}/M$ and $3.01\times10^{-13}/M$, respectively.

These diagnostics support regular-compatible motion over the computed interval. The 33--69 returns per integration
provide less section sampling than the more than 2400 returns of the two regular-compatible $N_0=0.043$ states.
Finite observation cannot establish a vanishing asymptotic exponent or exclude a long transient near regular
structures.

\subsection{Stability of the median rates}\label{sec:stability}

The baseline and refined medians of the five deeper wells agree within $4.7\%$, and the medians of the last two
% ADF
%windows within $8.1\%$ (Table~\ref{tab:six}); in $40000\le t/M\le60000$ every individual intermediate-well rate is
 windows within $8.11\%$ (Table~\ref{tab:six}); in $40000\le t/M\le60000$ every individual intermediate-well rate is
positive. Individual rates are less stable than the medians. The full discussion, with the window medians of
Fig.~\ref{fig:window} and the screening of individual rates, is in Appendix~\ref{app:numerics}.

%%%%%%%%%%%%%%%%%%%%%%%%%%%%%%%%%%%%%%%%%%%%%%%%%%%%%%%%%%%%%%%%%%%%%%%%%%%%%%%%%%%%%%%%%%%%%%%%%%%%%%%%%%%%%
\section{Dependence on the particle and field parameters}\label{sec:scans}

\subsection{\chgsec{Parameter scans}}\label{sec:paramscans}

The main comparison fixes the particle parameters while changing the background. To examine how much the outcome
depends on that choice, we also perform three shorter scans at $\eps=0.98$ and $N_0=0.3$, $0.5$, $0.9$. The first
varies $b=0$, $0.1$, $0.25$, $0.5$, $1$ at $\ell=1.6$; the second varies $\ell=0.8$, $1.2$, $1.6$, $2.4$, $3.2$ at
$b=0.25$. The third changes the overall mass scale while holding the dimensional particle and field parameters fixed.
Defining $\kappa=M/M_{\rm ref}$, it uses $\kappa=0.2$, $0.5$, $1$, $2$, $4$, so that $\ell=1.6/\kappa$ and
$b=0.25\kappa$. At fixed $N_0$, this is also the rescaling of the geometric transition length.

\begin{figure*}[t]
\centering
\includegraphics[width=\textwidth]{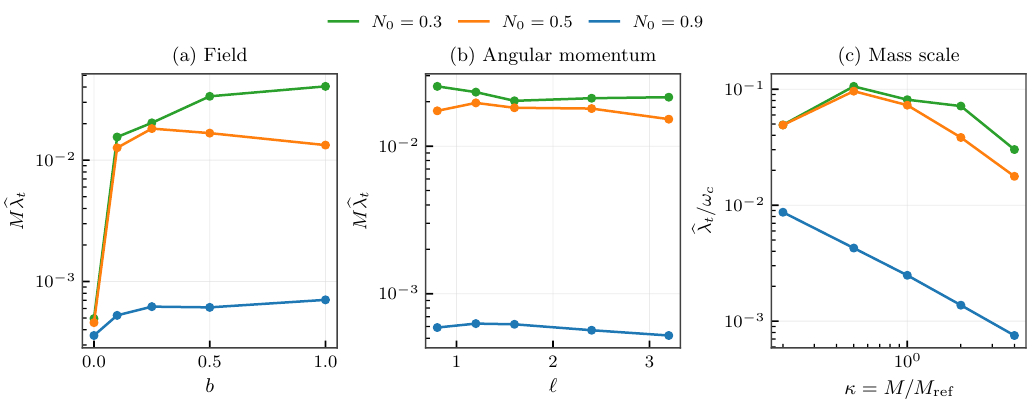}
\caption{Medians over eight selected initial states at $t/M=12000$ for scans of magnetic coupling (left), canonical
angular momentum (centre), and overall mass scale (right). The mass-scale panel uses $\lt/\omega_c=M\lt/|b|$, where
$\omega_c=|q\Binf|/m$ is fixed in that scan. Its common value of $t/M$ corresponds to different physical observation
times as $M$ varies. Each configuration has its own allowed interval and initial states. Connecting lines guide the
eye.}
\label{fig:scans}
\end{figure*}

For each configuration we construct eight initial states by Eqs.~\eqref{eq:seeds} and \eqref{eq:Ptheta} and use the
baseline numerical settings. There are 39 distinct configurations and 312 trajectories after counting the shared
central configuration once per background. The integrations reach $t/M=20000$; Fig.~\ref{fig:scans} compares their
common $t/M=12000$ snapshot. This scan has a shorter observation time and does not carry the paired $60000M$ median
tests of Sec.~\ref{sec:stability}. Its rates are therefore used to describe finite-time parameter dependence, without
assigning percent-level precision to every individual trajectory.

The no-field samples do not trigger alignment, consistently with spherical geodesic integrability. None of the 104
distinct shallow-well trajectories at $N_0=0.9$ triggers the coordinate-flow threshold by $t/M=12000$. The
corresponding counts are 91 of 104 at $N_0=0.5$ and 93 of 104 at $N_0=0.3$. These counts describe the prescribed line
samples; they do not estimate a phase-space area fraction. \chg{The Mathematica code, run independently over the
same 39 configurations, gives the same number of chaotic orbits in every configuration.}\why{C6}

The stronger finite-time stretching in the two deeper backgrounds persists over several particle and field choices,
but the trends are not uniformly monotone. For example, the field-strength median at $N_0=0.5$ reaches its largest
sampled value near $b=0.25$ and decreases at the two larger couplings. A nonzero sampled coupling does not locate the
onset of chaos at arbitrarily small field. Changing $b$, $\ell$, or $M$ changes the allowed region and the selected
initial states as well as the dynamical time scales.

For the mass-scale scan, a fixed comparison frequency avoids conflating a changed physical rate with a changed mass
unit. With
\begin{equation}\label{eq:omegac}
\omega_c=\frac{|q\Binf|}m,\qquad\frac{\lt}{\omega_c}=\frac{M\lt}{|b|},
\end{equation}
the right panel of Fig.~\ref{fig:scans} shows growth relative to this fixed frequency. The physical observation
duration still changes with $M$, because the integrations are compared at fixed $t/M$. Thus the scan is a finite-time
family of dynamical problems, not a stationary scaling law inferred from a common physical observation period.

The potential-depth bound remains useful for describing the energy available to an orbit, but it is not a sufficient
instability criterion. The zero-field limit is integrable even in a deep well, and the $N_0=0.043$ ensemble contains
both behaviors in one metric. Together, these observations attribute the diversity of trajectories to the coupled
geometry, magnetic field, and initial-state dependence, rather than to a single central redshift value.

\subsection{The depth of the gravitational well}\label{sec:depth}

Although it does not classify individual orbits, the depth of the well organizes when chaos appears. For
$\ell,b>0$ the deepest allowed point lies on the equator, at the inner end $R_{\rm in}$ of the allowed interval, so a
% ADF
%particle explores the band $f_{\rm in}\le f\le\eps^2$, with $f_{\rm in}=f(R_{\rm in})\ge N_0$. In the scans, the
 particle's motion is restricted to the band $f_{\rm in}\le f\le\eps^2$, with $f_{\rm in}=f(R_{\rm in})\ge N_0$. In the scans, the
shallow well $N_0=0.9$ has $f_{\rm in}=0.900$--$0.906$ in every configuration, so its particles explore at most
$0.90\le f\le0.96$, and none of its 104 trajectories aligns. The backgrounds $N_0=0.5$ and $0.3$ have
$f_{\rm in}=0.30$--$0.56$ in all configurations except the smallest mass scale, and with the field on 91 of their
96 trajectories at $N_0=0.5$ and 93 of 96 at $N_0=0.3$ align. At the smallest mass scale the orbits lie far outside the object, at $r\simeq12$--$23M$, where the geometry is that of an
extremal Reissner--Nordstr\"om black hole up to $O(r^{-4})$; there $f_{\rm in}\simeq0.84$, and the orbits are only weakly
chaotic, with $M\lt\simeq0.0026$.

\begin{figure}[t]
\centering
\includegraphics[width=\columnwidth]{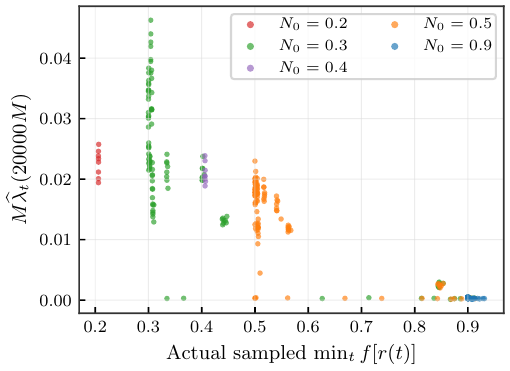}
\caption{Individual coordinate-time rates at $t=2\times10^4M$ against the smallest value of $f$ that each orbit
% ADF
%actually reached, for the matched ensemble ($N_0=0.2$--$0.5$) and the scans at $N_0=0.3$, $0.5$ and $0.9$ (Julia code;
%from the previous version). Orbits that reach deep into the well have large rates; orbits that stay near
 actually reached, for the matched ensemble ($N_0=0.2$--$0.5$) and the scans at $N_0=0.3$, $0.5$ and $0.9$ (Julia code). Orbits that reach deep into the well have large rates; orbits that stay near
$f\simeq0.9$ have rates close to zero. The points near zero at small $f$ include the runs without field. Different
$b$, $\ell$ and initial states are mixed, so the plot shows a trend, not a sharp threshold.}
\label{fig:fmin}
\end{figure}

To locate the change, we followed the matched particle of Eq.~\eqref{eq:params} around four more light-ring-free
% ADF
%backgrounds, $N_0=0.6$, $0.7$, $0.8$ and $0.85$, with the Mathematica code to $t=1.2\times10^4M$. These orbits stay
%inside the core, so $f_{\rm in}\simeq N_0$. Seven, four, five and none of the eight orbits align, and the Julia code
%finds the same within one orbit. Near the change the chaos is slow, $\lt=(2.6$--$4.5)\times10^{-3}/M$ at $N_0=0.7$ and
%$0.8$, so the fractions there are lower bounds. At $\eps=0.98$ the motion therefore becomes regular when the
%particle can no longer reach below $f\simeq0.85$, both inside the core and outside small objects.
 backgrounds, $N_0=0.6$, $0.7$, $0.8$ and $0.85$, with the Mathematica code to $t=1.2\times10^4M$. Their inner allowed radii probe
the central lapse, so $f_{\rm in}\simeq N_0$. Seven, four, five and none of the eight orbits align, and the Julia code
finds the same within one orbit. Near the change the finite-time growth is slow, $\lt=(2.6$--$4.5)\times10^{-3}/M$ at $N_0=0.7$ and
$0.8$, so additional orbits may align over longer observations. At $\eps=0.98$ these samples suggest a crossover
towards regular-compatible motion as the accessible well becomes shallower, around $f_{\rm in}\simeq0.85$;
they do not establish a sharp or universal regularity threshold.
Figure~\ref{fig:fmin} shows the same trend orbit by orbit, against the smallest value of $f$ that each orbit
actually reaches.

% ADF
%The physical reason is a separation of time scales. In flat space with a uniform field, the gyration across the
 A possible physical interpretation is an approximate separation of time scales. In flat space with a uniform field, the gyration across the
field and the motion along it are independent, and the motion is integrable. Around the compact object the two
motions are coupled only through the variation of $f$, $h$ and of the field over the region the particle visits. A
% ADF
%particle that explores only a narrow band of $f$ moves in an almost uniform background: its oscillation along the
%field is slow compared with the gyration, the two motions nearly decouple, and an approximate third invariant
%survives, much as the magnetic moment is nearly conserved for a charged particle in a slowly varying field. When the
%particle can enter a deep part of the well, the two motions exchange energy strongly at each passage, the approximate
%invariant is lost, and the motion becomes chaotic. The depth is therefore an organizing quantity, not a classifier:
 particle moving through metric and field profiles that vary slowly over a gyration, with slow motion along the
field, may exhibit nearly decoupled motions and an approximate additional invariant, much as the magnetic moment is
nearly conserved in a slowly varying field. Stronger spatial variation can enhance the coupling and allow chaos.
A narrow band of $f$ alone does not establish this separation of time scales, and the proposed mechanism has not
been directly tested by the present diagnostics. The depth is therefore an organizing quantity, not a classifier:
at $b=0$ the motion is integrable even in a deep well, and at $N_0=0.043$ orbits with the same band behave
differently. The value $f\simeq0.85$ is an empirical statement at $\eps=0.98$ and for the sampled $b$ and
$\ell$.

%%%%%%%%%%%%%%%%%%%%%%%%%%%%%%%%%%%%%%%%%%%%%%%%%%%%%%%%%%%%%%%%%%%%%%%%%%%%%%%%%%%%%%%%%%%%%%%%%%%%%%%%%%%%%
\section{Comparison with black holes}\label{sec:bh}

\subsection{What is known near a horizon}

% ADF
%Near a black-hole horizon at $r=r_H$ that is not extremal, $f\simeq2\kappa(r-r_H)$: the lapse vanishes with a
%finite slope, a static observer needs an acceleration that grows without bound to stay in place, and particles held
%there by external forces separate at the rate $\kappa$~\cite{Hashimoto:2016dfz,Dalui:2018qqv,Dalui:2019esx,Dalui:2020qpt}.
Near a nonextremal black-hole horizon at $r=r_H$ in a metric with $f=h$, $f\simeq2\kappa(r-r_H)$: the lapse vanishes with a
finite slope, a static observer needs an acceleration that grows without bound to stay in place, and particles near
unstable equilibria maintained by suitable external forces can separate at a rate approaching $\kappa$~\cite{Hashimoto:2016dfz,Dalui:2018qqv,Dalui:2019esx,Dalui:2020qpt}.
The ESM objects never have such a surface: for small $N_0$ the redshift at their centre is large, but there $f$ is
small and nearly constant rather than vanishing with a finite slope. A comparison of orbits around ESM objects and
around black holes therefore cannot test the near-horizon results directly. What it can do is compare the same
particle, coupled to the same magnetic field, around both kinds of objects.

\subsection{\chgsec{A direct comparison}}

\begin{table}[t]
\caption{
% ADF
%The same particle, $(\eps,\ell,b)=(0.90,6,0.40)$, around the ESM background $N_0=0.5$ and around black
%holes of the same mass, after $2\times10^4M$ (Julia code). The initial states are matched in two ways: the same
%conserved $E$ and $L$, or the same positions and the same momenta measured by a local static observer. For each case:
 Comparison of the ESM background $N_0=0.5$ with black holes of the same mass, using reference ESM parameters
$(\eps,\ell,b)=(0.90,6,0.40)$, after $2\times10^4M$ (Julia code). The initial states are matched in two ways: the same
conserved $E$ and $L$, or the same positions and the same local momenta, with $E$ and $L$ recomputed in each metric. For each case:
the number of aligned (chaotic) orbits out of eight and the median of $\lt$ over all eight, in units of $10^{-3}/M$.
No orbit is captured.}
\label{tab:bh}
\begin{ruledtabular}
\begin{tabular}{lcccc}
 & \multicolumn{2}{c}{\chg{same $E$, $L$}} & \multicolumn{2}{c}{\chg{same momenta}}\\
 & \chg{aligned} & \chg{$10^3M\lt$} & \chg{aligned} & \chg{$10^3M\lt$}\\
\hline
\chg{ESM, $N_0=0.5$} & \chg{4/8} & \chg{1.0} & \chg{4/8} & \chg{1.0}\\
\chg{Schwarzschild} & \chg{8/8} & \chg{25.8} & \chg{8/8} & \chg{12.4}\\
\chg{extremal RN} & \chg{8/8} & \chg{13.3} & \chg{6/8} & \chg{7.9}
\end{tabular}
\end{ruledtabular}
\end{table}

% ADF
%We followed the particle $(\eps,\ell,b)=(0.90,6,0.40)$ around the ESM background $N_0=0.5$ and around
%Schwarzschild and extremal Reissner--Nordstr\"om black holes of the same mass. The particle couples only to the
Starting from ESM states with $(\eps,\ell,b)=(0.90,6,0.40)$ at $N_0=0.5$, we compared motion around this
 background with motion around Schwarzschild and extremal Reissner--Nordstr\"om black holes of the same mass. The particle couples only to the
ordinary magnetic field, for which the exact potentials are $\mathcal A=R^2/2$ around the Schwarzschild black hole and
$\mathcal A=(R^2-1)/2$ around the extremal Reissner--Nordstr\"om one, whose charge belongs to the dark sector; for
the ESM background we use the regular solution of Sec.~\ref{sec:field}. Eight equatorial initial states with $P_r=0$
are placed at radii around $r=6.5M$ that are allowed in all three spacetimes. Since one cannot match everything at
once, we use two prescriptions: the same conserved $E$ and $L$ in every spacetime, or the same positions and the same
momenta measured by a local static observer as for the ESM states.  In the latter prescription, $E$ and $L$ are recomputed for each metric.

Table~\ref{tab:bh} shows the result after $2\times10^4M$. No orbit is captured. Around the ESM background four
of the eight orbits are aligned and the median rate is only $0.001/M$. Around the Schwarzschild black hole all eight
orbits align with both prescriptions, with medians of $0.026/M$ and $0.012/M$; around the extremal
Reissner--Nordstr\"om black hole eight and six, with medians of $0.013/M$ and $0.008/M$. For this choice of parameters,
more orbits are chaotic around the black holes and their rates are larger, with both prescriptions; the numbers,
however, depend on what is matched. With one set of parameters and eight orbits per case, this comparison is an
illustration, not a ranking of the spacetimes. Nor does it show that the horizon alone produces the instability:
the gravitational well of a black hole extends down to $f=0$, while that of this ESM background stops at $f=0.5$, and
Sec.~\ref{sec:depth} shows that the depth matters.

\subsection{Curvature and chaos}

The curvature does not decide how chaotic the motion is. Among the six backgrounds, the maximum of $K$ grows by
a factor of about 18 between $N_0=0.2$ and $0.043$, where it is about 24 times the value at the horizon of a
Schwarzschild black hole of the same mass, while the median rates grow by less than $50\%$ (Table~\ref{tab:six}).
% ADF
%This curvature is almost entirely of the matter (Ricci) type, set by the energy density of the fields, while the
%tidal (Weyl) part, which is all the curvature there is around a black hole, is small (Sec.~\ref{sec:curv}). Strong
 At the ESM curvature maximum the Ricci contribution dominates over the Weyl contribution (Sec.~\ref{sec:curv});
both can contribute to tidal effects. Schwarzschild has purely Weyl curvature, whereas Reissner--Nordstr\"om also
has nonzero Ricci curvature due to its electromagnetic field. Strong
curvature of this kind does not, by itself, make the motion more chaotic.

%%%%%%%%%%%%%%%%%%%%%%%%%%%%%%%%%%%%%%%%%%%%%%%%%%%%%%%%%%%%%%%%%%%%%%%%%%%%%%%%%%%%%%%%%%%%%%%%%%%%%%%%%%%%%
\section{Conclusions}\label{sec:conclusions}

We have studied charged-particle motion around regular ESM compact objects in an ordinary magnetic test field. The
field was constructed from the source-free Maxwell equation with regular central behavior and asymptotically uniform
normalization. \chg{The Wald potential is not a solution on these backgrounds, and the regular field is weaker inside
the object, by up to $70\%$ at the centre of the near-threshold background.}\why{C12} Expressing the geometry,
Hamiltonian, and numerical diagnostics in ADM-mass units provides a common convention for comparing different
backgrounds.

The six selected geometries have neither horizons nor light rings. At fixed $(\eps,\ell,b)=(0.98,1.6,0.25)$, all
selected trajectories at $N_0=0.2$, $0.3$, $0.4$, $0.5$ exhibit alignment and positive late-time stretching, supported
by scattered Poincar\'e sections. Close to the light-ring boundary, at $N_0=0.043$, the same diagnostics identify six
states with chaotic signatures and two compatible with regular motion\chg{, the same orbits in two independent
codes}.\why{C8} At $N_0=0.9$, all eight states remain nonaligning, trace closed sections, and show decreasing
cumulative rates on the observed interval. Charged-particle chaos therefore does not require a light ring, and a deep
well does not by itself make every trajectory chaotic.

% ADF
%The results also give a physical picture. Across all our runs chaos appears only when the particle can reach
%deep enough into the gravitational well, below $f\simeq0.85$ at $\eps=0.98$, where the gyration and the motion along
%the field stop being nearly independent. The chaos does not follow the curvature, which is strong but mostly of the
The results also suggest a physical picture. In the samples at $\eps=0.98$, alignment correlates with access to deeper parts of the well, with a crossover towards regular-compatible motion near $f\simeq0.85$. Approximate separation of gyration and motion along the field is a possible interpretation that requires further testing. The chaos does not follow the curvature, which is strong but mostly of the
matter type: between $N_0=0.2$ and $0.043$ its maximum grows eighteenfold while the rates change by less than $50\%$.
% ADF
%The proper-time rates exceed the coordinate-time ones by $23$--$50\%$, as the mean clock rate along the orbits
%requires. For the same particle, Schwarzschild and extremal Reissner--Nordstr\"om black holes of the same mass give
%more chaotic orbits than an ESM object, at least for the parameters we tested. The chaotic orbits have
For the five deeper wells, the direct proper-time medians exceed the coordinate-time ones by $23$--$50\%$; these finite-time medians need not obey the asymptotic clock relation exactly. For the same particle, Schwarzschild and extremal Reissner--Nordstr\"om black holes of the same mass give more chaotic orbits than an ESM object, at least for the parameters we tested. The coordinate-time ensemble medians for the five deeper wells correspond to
$1/\lt\simeq33$--$55M$, i.e., between about $1.6$ and $2.7\,$ms for $M=10M_\odot$ and between $11$ and $18\,$min for
$M=4\times10^6M_\odot$: dynamical times of the innermost region, comparable to the orbital periods
there.

Paired integrations through $t/M=60000$ establish the stability of the specified finite-time medians under numerical
refinement and successive late windows. They do not establish stationarity of every individual rate: 23
intermediate-well and nine near-threshold numerical records retain variations above the individual screening level.
The evidence for chaos and finite-time coexistence should be distinguished from a determination of infinite-time
Lyapunov exponents. Likewise, the nonaligning samples do not exclude eventual instability after a longer transient.

The shorter particle-parameter scans support a dependence on the magnetic coupling, angular momentum, and physical
scale, while illustrating why the central lapse is not a universal classifier. A larger, area-weighted section
sample would be needed to quantify the relative phase-space volume occupied by regular and chaotic motion. Extending
the analysis to radiative particles or collective plasma dynamics would address the separate question of how these
orbital structures affect observable signals. Other natural extensions are a particle charged under the dark
$U(1)$ field, which adds the electric potential of the object to the Hamiltonian; rotating ESM objects; spinning
particles~\cite{Suzuki:1996gm,Hartl:2002ig,Zelenka:2019nyp,Dalui:2026spin}; and black-hole runs in which the orbits
probe the well progressively deeper while staying outside the horizon. For extreme-mass-ratio inspirals around such
% ADF
%objects~\cite{Babak:2017tow,Destounis:2021mqv}, the role of the depth of the well found here suggests where chaotic
%imprints on the waveform should be expected.
objects~\cite{Babak:2017tow,Destounis:2021mqv}, assessing possible chaotic imprints on the waveform would also require the forces and dissipative evolution appropriate to the inspiralling body.

\begin{acknowledgments}
S.D. thanks the Yukawa Institute for Theoretical Physics, Kyoto University, for its hospitality during his visit,
when this work was carried out.
% Add grant numbers here.
\end{acknowledgments}

\section*{Data availability}
The Julia sources, dependency manifest, full initial states, numerical configurations, orbit diagnostics, and table
and figure reconstruction scripts are available from the authors upon reasonable request. The numerical archive
includes all integration records and the individual-rate screening results. No initial state is excluded from the
reported ensemble medians. \chg{The Mathematica notebooks and the C code used for the independent checks are also
available upon request.}\why{C14}

%%%%%%%%%%%%%%%%%%%%%%%%%%%%%%%%%%%%%%%%%%%%%%%%%%%%%%%%%%%%%%%%%%%%%%%%%%%%%%%%%%%%%%%%%%%%%%%%%%%%%%%%%%%%%
\appendix

\section{Construction of the regular magnetic field}\label{app:field}

We solve Eq.~\eqref{eq:maxwell} by integrating one regular solution $u(R)$ and then fixing its amplitude. With
$s=\sqrt{N_0}$, $k=(1-s)/s$, and $d=M/r_0$, the central series is
\begin{align}\label{eq:A1}
u(R)&=R^2\left[1+c_4(dR)^4+c_8(dR)^8+\cdots\right],\nonumber\\
c_4&=\frac{2k}7,\qquad c_8=-\frac{2k}{11}-\frac{37k^2}{1925}.
\end{align}
It supplies starting data where $(dR)^4\ll s$. The integration domain is $10^{-6}/d\le R\le10^3/d$, and the dependent
variables are $u/R^2$ and its derivative with respect to $\ln R$.

At the outer endpoint, $(u,u')$ is projected onto the growing and decaying solutions of the asymptotic extremal
Reissner--Nordstr\"om operator,
\begin{equation}\label{eq:A2}
G_0(R)=R^2-1,\qquad D_0(R)=\frac{2R-1}{2(R-1)^2}.
\end{equation}
If $c_g$ is the growing-mode coefficient, the normalized solution is $\mathcal A=u/(2c_g)$. This procedure retains the
decaying dipole contribution. The ESM operator approaches the asymptotic operator only at large radius, so the finite
outer boundary is also included in the field-domain checks.

Values of the field and its first two logarithmic derivatives define a piecewise quintic Hermite interpolant. Its own
derivatives enter both the orbital Hamiltonian and the variational equations. This ensures that the field, force, and
tangent flow describe the same interpolated Hamiltonian between nodes. The integration tolerances and grid refinement
are specified with the orbital procedure in Sec.~\ref{sec:method}.

The profile was also obtained independently with a fourth-order Runge--Kutta integration in C and with
% ADF
%Mathematica's \texttt{NDSolve} at 45-digit working precision; the normalizations agree to $10^{-12}$, and for $N_0=1$
%the codes return $\mathcal A=R^2/2$ exactly. To first order in $1-s$ the equation can be solved by hand, which gives
 Mathematica's \texttt{NDSolve} at 45-digit working precision; the normalizations agree to $10^{-12}$. In a flat-space test with $f=h=1$, the codes recover $a(r)=\Binf r^2/2$ to numerical precision. To first order in $1-s$ the equation can be solved by hand, which gives
$B_c/\Binf=1-2(1-s)/3+O[(1-s)^2]$, i.e., $0.9658$ for $N_0=0.9$ against $0.9653$ from the numerical solution.

\section{\chgsec{Numerical configurations and consistency tests}}\label{app:numerics}

\chg{This appendix collects the numerical material of v4 that was moved out of the main text without changes (marked
``moved''), and the comparison with the Mathematica and C codes.}\why{C11}

\begin{table}[b]
\caption{Numerical configurations for the 48-state comparison. Relative and absolute tolerances apply to the
dimensionless integration variables. The radial domain and the physical initial states are identical within each
baseline/refined pair.}
\label{tab:config}
\begin{ruledtabular}
\begin{tabular}{lcc}
 & Baseline & Refined\\
\hline
Orbital relative tolerance & $3\times10^{-12}$ & $3\times10^{-13}$\\
Orbital absolute tolerance & $3\times10^{-14}$ & $3\times10^{-15}$\\
Maximum step $\Delta t/M$ & 1 & 0.5\\
Magnetic grid nodes & 10001 & 20001\\
Field relative tolerance & $10^{-12}$ & $10^{-13}$\\
Field absolute tolerance & $10^{-14}$ & $10^{-15}$
\end{tabular}
\end{ruledtabular}
\end{table}

\paragraph*{Acceptance criteria.} Every integration must reach the target with a
maximum relative Hamiltonian error below $10^{-8}$, and paired initial numerical energies must agree within
$10^{-10}$ in relative terms. For $N_0=0.043$, $0.2$, $0.3$, $0.4$, $0.5$, we additionally fix the following median
criteria. At $T=60000$, baseline and refined medians of both rates in Eq.~\eqref{eq:rates} must agree within $5\%$
relative to the baseline value. The medians in $20000\le T\le40000$ and $40000\le T\le60000$ must be positive and agree
within $10\%$ relative to the first window, for both clocks and both configurations. This gives two refinement
comparisons and four temporal comparisons per background. At $N_0=0.9$, where rates may approach zero, we use absolute
differences, temporal decline, sections, and alignment rather than a relative-percentage criterion.

These tests assess finite-time ensemble medians. We separately identify individual records whose rate changes by more
than $10\%$ between the last two windows, retaining them in all medians. Neither a stable median nor accurate energy
conservation establishes an asymptotic exponent for every orbit. Implementation checks include
analytic-versus-automatic-differentiation Jacobians and short integrations with an independent fourth-order
Gauss--Legendre method. An independent reconstruction from the stored growth logarithms checks the reported window
rates and their aggregation. These checks support numerical consistency without replacing the finite-time limitations
of the dynamical diagnostics.

\begin{figure*}[t]
\centering
\includegraphics[width=\textwidth]{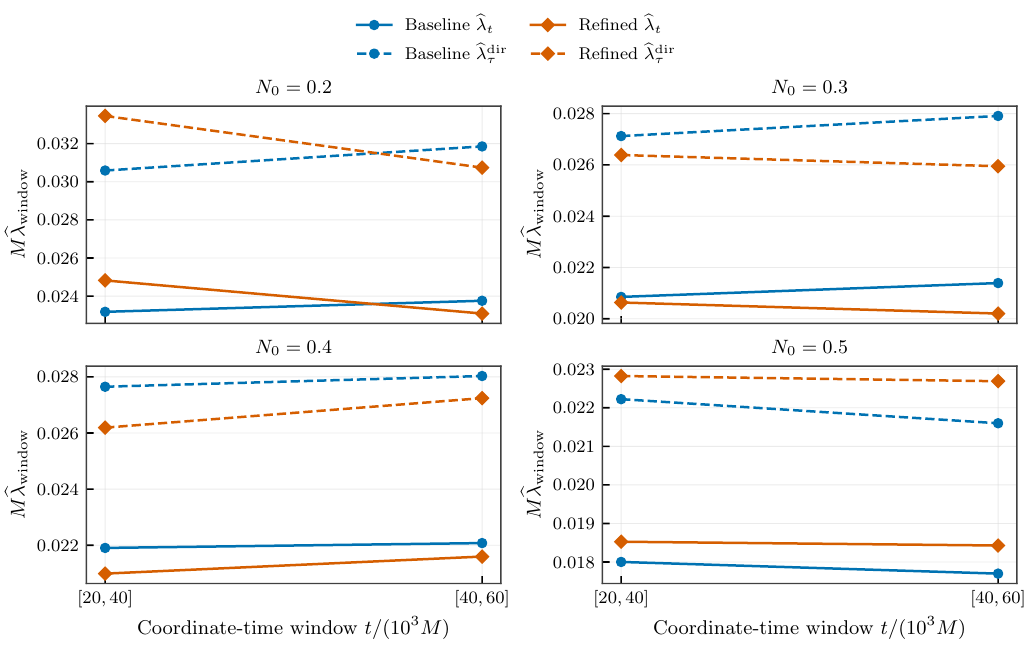}
\caption{Median window rates for the four intermediate backgrounds. Each point represents one of the two labeled
intervals, $20000\le t/M\le40000$ and $40000\le t/M\le60000$. They are window averages, not cumulative or
instantaneous rates. Each proper-time rate uses the orbit's actual proper-time interval between the common coordinate
endpoints. All sixteen relative changes between the two windows are below $10\%$.}
\label{fig:window}
\end{figure*}

\paragraph*{Stability of the median rates.} The eight baseline/refined
cumulative-median comparisons for the intermediate wells satisfy the $5\%$ criterion, with maximum difference
$4.680\%$. The sixteen comparisons between the final two window medians satisfy the $10\%$ criterion, with maximum
change $8.108\%$. Figure~\ref{fig:window} displays the positive late-window medians for both clocks. In
$40000\le t/M\le60000$, every individual intermediate-well rate is also positive; the smallest coordinate and direct
proper-time values are $0.01613/M$ and $0.01944/M$. This sustained growth is stronger evidence than an early alignment
flag alone.

At $N_0=0.043$, the cumulative-median refinement differences are $2.892\%$ in coordinate time and $4.372\%$ in direct
proper time. The four temporal median changes range from $0.571\%$ to $3.639\%$, so this mixed ensemble also meets all
six consistency criteria. The medians include its two regular-compatible states as well as its six states with
chaotic signatures.

The quantitative limitation concerns individual trajectories. In the intermediate wells, 23 of the 64 numerical
records, representing 18 physical initial states, show a change above $10\%$ in at least one individual rate between
the final two windows. At $N_0=0.043$, the same screening identifies nine of 16 records on six physical states. Four of
these records belong to seeds 1 and 2, for which relative changes of rates near zero are particularly uninformative;
the other five concern four states with chaotic signatures. All such records remain in the reported medians. Their
individual late-time rate stationarity is unresolved, so the successful ensemble tests do not certify an asymptotic
plateau for each trajectory.

\begin{figure*}[t]
\centering
\includegraphics[width=\textwidth]{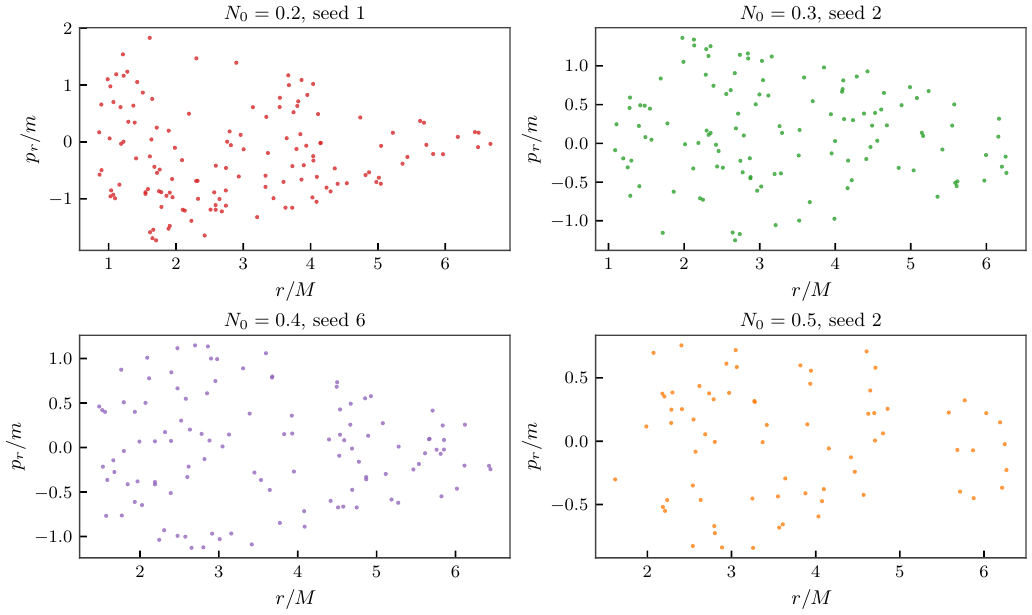}
\caption{Individual Poincar\'e sections for the intermediate backgrounds: $N_0=0.2$ seed 1, $0.3$ seed 2, $0.4$ seed
6, and $0.5$ seed 2. Each panel shows crossings of one trajectory over $0<t/M\le20000$, at $\theta=\pi/2$ with
$\Pi_\theta>0$. The plotted momenta are $p_r/m$. The scattered sections complement the alignment and late-time
stretching diagnostics.}
\label{fig:single}
\end{figure*}

\paragraph*{\chg{Agreement of the three codes.}} \chg{The Mathematica code (Sec.~\ref{sec:integration})
reproduces the alignment classification of every orbit of the six backgrounds (Fig.~\ref{fig:overview}) and the
number of chaotic orbits in every one of the 39 scan configurations. For $N_0=0.5$, $0.4$, $0.3$, $0.2$ and $0.043$
its median coordinate-time rates at $t=1.2\times10^4M$ are $18.4$, $21.3$, $19.5$, $22.7$ and $28.5$ in units of
% ADF
%$10^{-3}/M$, within the scatter between orbits of the Julia medians of Table~\ref{tab:six}; for $N_0=0.9$ it is
%$0.64\times10^{-3}/M$, close to the value $(\ln t)/t=0.78\times10^{-3}/M$ of a regular orbit at that time. Its
$10^{-3}/M$, qualitatively consistent with the Julia results of Table~\ref{tab:six} at $t=60000M$. The different endpoints and perturbation norms preclude a precision comparison. For $N_0=0.9$ the Mathematica median is $0.64\times10^{-3}/M$, of the same order as the illustrative estimate $M\lt\sim(\ln T)/T=0.78\times10^{-3}$ for a regular orbit with linear tangent-vector growth, rather than a universal finite-time value. Its
relative energy error stays below $3\times10^{-10}$
over $3\times10^4M$ in long matched runs and below $8.2\times10^{-8}$ at every section crossing in the scans, and its
$\GALI$ routine was tested on an integrable oscillator and an integrable saddle. The C code reproduces the initial
states to ten digits, the regular orbits to about $10^{-4}$, and the medians of the chaotic rates within the scatter
between orbits; with the two-trajectory method, a chaotic orbit at $N_0=0.01$ gives the same exponent as the
tangent-vector method up to $300M$ to seven digits.}\why{C6}

\section{\chgsec{Closed-form expressions for the curvature}}\label{app:curvature}

\chg{For the metric~\eqref{eq:metric}, with a prime denoting $d/dr$ in this paragraph, the independent components of the
Riemann tensor in the orthonormal frame of a static observer are
\begin{align}
\mathcal A_K&\equiv R^{\hat t\hat r}{}_{\hat t\hat r}=\frac{h\left(f'^2-2ff''\right)-ff'h'}{4f^2},\nonumber\\
\mathcal B_K&\equiv R^{\hat t\hat\theta}{}_{\hat t\hat\theta}=-\frac{hf'}{2rf},\nonumber\\
\mathcal C_K&\equiv R^{\hat r\hat\theta}{}_{\hat r\hat\theta}=-\frac{h'}{2r},\nonumber\\
\mathcal D_K&\equiv R^{\hat\theta\hat\varphi}{}_{\hat\theta\hat\varphi}=\frac{1-h}{r^2},
\end{align}
In terms of these, the Kretschmann scalar and the square of the Weyl tensor are~\cite{Cherubini:2002gen,MTW:1973}
\begin{align}
K&=4\left(\mathcal A_K^2+2\mathcal B_K^2+2\mathcal C_K^2+\mathcal D_K^2\right),\nonumber\\
C_{abcd}C^{abcd}&=\tfrac43\left(\mathcal A_K-\mathcal B_K-\mathcal C_K+\mathcal D_K\right)^2.
\end{align}
For the ESM family, $d(R\sqrt f)/dR=S=\sqrt N$ gives $1+p=RS/Y$, $h=(1+p)^{-2}$ and
\begin{align}
r^2\mathcal A_K&=\frac{2p-p^2-\sigma}{(1+p)^2},& r^2\mathcal B_K&=-\frac{p}{(1+p)^2},\nonumber\\
r^2\mathcal C_K&=\frac{\sigma-p}{(1+p)^2},& r^2\mathcal D_K&=\frac{p^2+2p}{(1+p)^2},
\end{align}
with $p$ and $\sigma$ of Eqs.~\eqref{eq:p} and \eqref{eq:sigma}. This gives Eq.~\eqref{eq:Kpsigma} and
\begin{align}
r^4C_{abcd}C^{abcd}&=\frac{16(3p-\sigma)^2}{3(1+p)^4},\nonumber\\
% ADF
%r^2R_{\rm Ricci}&=\frac{2\sigma}{(1+p)^2},\nonumber\\
r^2\mathcal R&=\frac{2\sigma}{(1+p)^2},\nonumber\\
8\pi\rho\,r^2&=\frac{p^2+2\sigma}{(1+p)^2},
\end{align}
where $\rho$ is the energy density measured by a static observer. With $\sigma=0$ and $p=M/(r-M)$ these formulas give
back the extremal Reissner--Nordstr\"om black hole, for which $KM^4=48\xi^6-96\xi^7+56\xi^8$ with $\xi=M/r$.

For small $N_0$ the maximum lies at $dR\sim N_0^{1/8}$. There the metric depends on $R$ only through the combination
$dR/N_0^{1/8}$, apart from a constant factor in $f$, which gives, as $N_0\to0$,
\begin{equation}
K_{\max}M^4\simeq\frac{14.5}{\sqrt{N_0}},\qquad r_{\max}\simeq0.64\,N_0^{1/8}M.
\end{equation}
For $N_0=0$ one finds $f\simeq(dR)^8/25$ and $h\to1/25$ near the centre, and $Kr^4\to3008/625$. This is a curvature
singularity, weaker than the $r^{-6}$ growth inside a Schwarzschild black hole; around it, space is a cone that keeps
only $1/25$ of the full solid angle, as around a global monopole~\cite{Barriola:1989hx}.}\why{C3}

\bibliography{refs}

\end{document}